\documentclass[aps,pra,epsfigure,twocolumn,superscriptaddress,nofootinbib]{revtex4-1}
\usepackage[colorlinks=true,linkcolor=blue,urlcolor=blue,citecolor=blue,pdfusetitle]{hyperref}
\usepackage[utf8]{inputenc}
\usepackage{graphicx}
\usepackage{subcaption}
\usepackage[english]{babel}
\usepackage{amsmath}
\usepackage{ragged2e}
\usepackage{graphicx,epstopdf}
\usepackage{float}
\usepackage{blindtext}
\usepackage{comment}
\usepackage[table,xcdraw]{xcolor}
\usepackage{lipsum}
\usepackage{amsfonts}
\usepackage{bbm}
\usepackage{amssymb}
\usepackage{enumerate}
\usepackage{color}
\usepackage{latexsym}
\usepackage{physics}
\usepackage{times,txfonts}

\newcommand{\Acal}{\mathcal{A}}
\newcommand{\Bcal}{\mathcal{B}}

\newcommand{\Dcal}{\mathcal{D}}

\newcommand{\Hcal}{\mathcal{H}}

\newcommand{\Lcal}{\mathcal{L}}

\newcommand{\Qcal}{\mathcal{Q}}
\newcommand{\Rcal}{\mathcal{R}}

\newcommand{\Wcal}{\mathcal{W}}

\newcommand{\Zcal}{\mathcal{Z}}

\newcommand{\dbar} {\ensuremath{\,\mathchar'26\mkern-12mu d}}

\begin{document}

\title{Information-Geometric Bound for the Caloric Effect}

\author{Clebson Cruz}
\email{clebson.cruz@ufob.edu.br}
\affiliation{Universidade Federal do Oeste da Bahia - Campus Reitor Edgard Santos.  Rua Bertioga, 892, Morada Nobre I, 47810-059 Barreiras, Bahia, Brazil.}

\date{\today}

\begin{abstract}
In this paper, we present the information-geometric bounds on the caloric response of quantum systems at thermal equilibrium. From the quantum Maxwell relation, we express the isothermal entropy change and the reversible adiabatic temperature response in terms of the Kubo covariance between the Hamiltonian and a generalized-force operator. In this regard, we introduce the relative quantum variance to characterize the contribution of noncommuting fluctuations in the caloric response of the system at thermal equilibrium. The obtained bound is examined using an analytically solvable two-level system with transverse and longitudinal fields. The results show that the bound is exactly saturated in the commuting limit. Conversely. for finite transverse coupling, the noncommutativity between the Hamiltonian and the generalized force produces a positive separation between the integrated bound and the actual entropy change. Thus, this work provides a connection between equilibrium caloric potentials, canonical correlations, and quantum information geometry, clarifying how noncommuting fluctuations influence the bounds on the caloric response of a quantum system.

\end{abstract}


\maketitle

\section{Introduction}

The caloric effect describes the change in the thermodynamic properties of a system induced by the variation of an external working parameter, such as magnetic field, electric field, or pressure \cite{Wang2026,DEOLIVEIRA201089,Franco2018Magnetocaloric,reis2020magnetocaloric}. In particular, the isothermal entropy change, and the reversible adiabatic temperature change, are commonly employed to characterize the caloric response of a material \cite{DEOLIVEIRA201089,Franco2018Magnetocaloric,reis2020magnetocaloric}. These quantities are directly connected to the modification of the equilibrium energy spectrum and the corresponding thermal populations when the external parameter is varied. In this regard, the characterization of caloric potentials requires an understanding of how the microscopic properties of the working substance determine its macroscopic thermodynamic response.

Although substantial advances have been made in the centenary history of the study of caloric effects, the caloric potential of quantum-thermodynamic systems remains largely unexplored \cite{cruz_quantum_2025}. Conventional thermodynamic formalisms applied to describe caloric effects in emerging quantum materials \cite{reis2020magnetocaloric,Franco2018Magnetocaloric,Smith2012Materials} typically do not explicitly account for intrinsically quantum features, including coherence, entanglement, and the information geometry of the quantum states. This gap motivates a systematic study of the quantum contributions to caloric responses, which may enable energy-conversion protocols at quantum length scales and support quantitative assessments of the energetic costs of quantum operations \cite{PhysRevLett.124.130601,Linpeng2022Energetic}, quantum computation \cite{Jaschke2022Is,Arrachea2022Energy}, and nanoscale heat-engine implementations \cite{PhysRevLett.112.030602,PhysRevLett.126.180605}.

In a recent work, Cruz \textit{et al.} \onlinecite{cruz_quantum_2025} developed a quantum formulation of the caloric effect based on the Maxwell relation for the Helmholtz free energy. Within this framework, the isothermal entropy variation is related to the temperature derivative of the expectation value of a generalized-force operator. This formulation provides a connection between the thermodynamic response of the system and the variation of its microscopic Hamiltonian. However, the Maxwell relation alone does not explicitly distinguish the contribution of noncommuting generalized-force fluctuations from the ordinary statistical variance. In this context, it is useful to examine the equilibrium caloric response through the canonical correlations of quantum statistical mechanics.

In this regard, Kubo covariance provides a natural framework for describing equilibrium correlations and their connection with linear response theory \cite{kubo1957,Shitara_2016,Doyon_2021,Hayashi_2002,NAKAMURA2025130286,floerchinger2026responsetheoryquantumfields,petz1993bogoliubov,petz1994geometry,PETZ199681}. Unlike the ordinary statistical covariance, the canonical correlation incorporates the noncommutativity between observables and the equilibrium density operator through an integration over imaginary time \cite{kubo1957,petz1993bogoliubov}. This structure is directly related to quantum information geometry, where the Kubo--Mori--Bogoliubov (KMB) metric characterizes the sensitivity of equilibrium Gibbs states to variations of external parameters \cite{petz1994geometry,Shitara_2016}. An important consequence of this formulation is the distinction between the canonical autocorrelation and its ordinary statistical variance \cite{Frerot_2016,Hayashi_2002}.  For commuting operators, both quantities coincide, whereas for noncommuting operators their difference is associated with quantum fluctuations. This difference is characterized by the quantum variance introduced by Fr\'{e}rot and Roscilde \cite{Frerot_2016}, which provides a way to quantify the noncommuting contribution to the equilibrium fluctuations of an observable.

In the context of the quantum formulation of the caloric effect developed by Cruz \textit{et al.} \cite{cruz_quantum_2025}, this distinction becomes relevant, since, as we demonstrate in this paper, the isothermal entropy response depends on the canonical correlation between the total Hamiltonian and the generalized-force operator. On the other hand, the static susceptibility, which is directly connected to the KMB information metric \cite{floerchinger2026responsetheoryquantumfields,NAKAMURA2025130286,Doyon_2021}, is determined by the canonical autocorrelation of the generalized force for a Hamiltonian that depends linearly on the working parameter. Therefore, the canonical-correlation formalism provides one path toward establishing a relationship between the equilibrium caloric response and the information-geometric properties of the thermal state, and the relationship between these quantities can be employed to define a thermodynamic bound on the equilibrium caloric response of a quantum system.

In this paper, we investigate the caloric properties of a quantum system at thermal equilibrium using the Kubo covariance and the corresponding information-geometric metric. We first express the isothermal entropy variation and the reversible adiabatic temperature response in terms of canonical correlations, extending the covariance-based interpretation of the quantum Maxwell relation. Subsequently, we introduce the relative quantum variance of the generalized-force operator and employ the Cauchy--Schwarz inequality for the Kubo scalar product to obtain an upper bound on the isothermal caloric response. To examine its physical meaning, we consider an analytically solvable two-level system described by transverse and longitudinal magnetic fields. Our results show that the bound is exactly saturated in the commuting limit, whereas finite transverse field produces a positive separation between the bound and the actual entropy change. In this way, we establish a connection between quantum information geometry and the equilibrium constraints on the caloric response, without assuming a particular nonequilibrium driving protocol.

\section{Covariance-Based Caloric Response of a Quantum System at Thermal Equilibrium}

Quantum thermodynamics aims to leverage intrinsically non-classical resources to enhance energy conversion efficiencies in order to surpass classical bounds \cite{myers2022quantum,deffner2019quantum,campaioli2023colloquium}. Although significant advances have been made in the recent years, the theoretical characterization and quantitative understanding of caloric potentials in quantum systems remain incomplete, especially their relationship with genuine quantum features \cite{reis2020caloric,cruz_quantum_2025}.
In a recent work by Cruz et al. \cite{cruz_quantum_2025}, a quantum counterpart for the Maxwell Relation for the Helmholtz free energy for a quantum system at thermal equilibrium was derived
as
\begin{equation}\label{eq:mx}
\left(\frac{\partial S}{\partial \lambda}\right)_T= - \left(\frac{\partial \left\langle \Acal \right\rangle}{\partial T}\right)_\lambda,
\end{equation}
where $\Acal= {d \Hcal (\lambda)}/{d \lambda}$ is a generalized force operator associated with the control parameter $\lambda$ (for details, see Appendix \ref{ap:theo}). This result is obtained from a population-based framework, which is suitable for weak-coupling and quasi-static regimes, as commonly encountered in spin-cluster models and metal–complex working substances \cite{cruz,cruz2022,cruz2022quantum,cruz2024entanglement}. In this regard,
the above equation marks an important advance in characterizing the caloric properties of a quantum system, offering a deeper understanding of how thermal characteristics are connected to the behavior of the energy levels and the populational changes at thermal equilibrium.  

On the other hand, although this result represents a population-based framework \cite{cruz2022}, quantum effects directly affected by energy level crossings at thermal equilibrium, due to the change of a working parameter $\lambda$, such as quantum discord and entanglement, can play a significant role in their quantum thermodynamics even at thermal equilibrium \cite{cruz2022quantum,cruz_quantum_2025,castorene2025quantum,cruz2024entanglement}. In particular, these systems can exhibit the emergence of quantum correlations and may relax into steady states with non-negligible off-diagonal elements in the density matrix, related to the existence of an entangled ground state\cite{cruz2022quantum}. In this context, the emergence of quantum correlations can be observed through the measurement of the thermodynamic properties of these quantum systems \cite{wiesniak2005magnetic,Vedral_2004,PhysRevA.73.012110,vedral2008quantifying,Marcin:08}. Therefore, from Eq. \eqref{eq:mx}, even when the system is in thermal equilibrium, the caloric behavior of these systems can still be affected by the emergence of quantum correlations arising from energy level crossings, which in turn may modify the energy exchange during thermodynamic processes carried out on it \cite{cruz2022quantum,castorene2025quantum}.
Therefore, as demonstrated on references \cite{cruz_quantum_2025}, studying the caloric potential of these systems must consider the significance of the changes of its quantum characteristics (due to quantum level crossings \cite{castorene2025quantum}), even when they are in thermal equilibrium \cite{cruz2022quantum}. Let us dive into the study of the caloric behavior of a quantum system at thermal equilibrium, investigating the role of genuine quantum effects originating from the noncomutative behavior of the elements of a given Hamiltonian. 

\subsection{Covariance--Based Maxwell Relationship}

Consider an arbitrary generalized force operator $\Acal$, whose expectation value is given by $\langle \Acal\rangle = \mathrm{Tr}(\rho \Acal)$. Let the Hamiltonian of the system be decomposed as $\Hcal = \Hcal_{int} + \Hcal_{ext}$, where $[\Hcal_{int},\Hcal_{ext}] \neq 0$.
 By differentiating the expectation value with respect to the temperature (for a detailed derivation, see Appendix \ref{ap:01}), we obtain
\begin{align}\label{eq:thermal_deriv_main}
\frac{\partial \langle \mathcal{A} \rangle}{\partial T} = \frac{1}{k_B T^2} \langle \mathcal{H} , \mathcal{A} \rangle_{\text{Kubo}},
\end{align}
where \begin{align}\label{eq:kubo_main}
\langle \mathcal{H} , \mathcal{A} \rangle_{\text{Kubo}} = \int_{0}^{1} \langle e^{\alpha \beta \mathcal{H}} \mathcal{H} e^{-\alpha \beta \mathcal{H}} \mathcal{A} \rangle d\alpha - \langle \mathcal{H} \rangle \langle \mathcal{A} \rangle
\end{align}
is the so-called \textit{Kubo Covariance} (\textit{Kubo Correlation} or  Canonical Correlation)\cite{kubo1957}, which is the quantum generalization of classical statistical covariance, with $\beta = 1/k_B T$ \cite{Shitara_2016}. {In general, the canonical correlation takes into account the noncommutativity between observables and the equilibrium density operator through an integration over imaginary time, since} the term $e^{\alpha \beta \mathcal{H}} \mathcal{H} e^{-\alpha \beta \mathcal{H}}$ looks similar to the temporal evolution of an operator in the Heisenberg representation  with an imaginary time ($\tau = - i \hbar \alpha \beta$) \cite{Sakurai:Book, Wick1,Wick2,Wick3,Wick4,ai2026coupled}. This quantum imaginary-time evolution, is also known as \textit{Wick rotation}  \cite{Wick1,Wick2,Wick3,Wick4,ai2026coupled}, connecting the thermal structure of a system to an imaginary temporal evolution. Thus, the term $e^{\alpha \beta \mathcal{H}} \mathcal{H} e^{-\alpha \beta \mathcal{H}}$ in Eq. \eqref{eq:kubo_main} describes how an operator evolves along the temperature axis ($\beta$).

{However, in the particular case where one of the observables is the total Hamiltonian, this integration reduces
exactly to the ordinary equilibrium covariance, as demonstrated in Appendix \ref{ap:01}. It is important to highlight that, this observation does not invalidate the Kubo representation in Eq. \eqref{eq:thermal_deriv_main}, it still depends on the quantum Hamiltonian and its equilibrium energy spectrum and the corresponding thermal populations. In a Physical point of view, this specific correlation cannot independently identify, on its own, diagnose quantum coherence originating from non-commuting terms in the Hamiltonian. On the other hand, The noncommutative structure of the canonical correlation becomes more explicit when the imaginary-time evolution acts on an observable that does not commute with the Hamiltonian.
} 


Conversely, from a geometrical point of view,  the term $\langle \mathcal{H} , \mathcal{A} \rangle_{\text{Kubo}}$ defines the Riemannian metric on the state space of a finite quantum system, often referred to as the \textit{ Kubo-Mori-Bogoliubov (KMB) scalar product}\footnote{The so-called Kubo-Mori-Bogoliubov (KMB) scalar product is defined, in a standard way, as $$
\langle A , B \rangle_{\mathrm{KMB}} =
\int_{0}^{1} d\lambda \;
\mathrm{Tr}\!\left( \rho^{\lambda} A \rho^{1-\lambda} B \right)
-
\langle A \rangle \langle B \rangle,
$$
which is similar to Eq. \eqref{eq:kubo_main}. It appears naturally in the linear response and geometry of thermal states \cite{Miller_2025,floerchinger2026responsetheoryquantumfields,Shitara_2016}.} \cite{Miller_2025,Lutz_2019,floerchinger2026responsetheoryquantumfields,NAKAMURA2025130286,Crooks_2007}.  In this context, 
the imaginary-time correlation functions obtained through Kubo covariance, Eq. \eqref{eq:kubo_main}, are the only way to guarantee consistent dissipation relationships \cite{floerchinger2026responsetheoryquantumfields}. Thus, if the imaginary-time correlation is high, it means that a small change in temperature or energy levels will cause a large change in the expectation value  of a given observable $\mathcal{A}$. Such response function is directly related to the quantum information geometry \cite{Shitara_2016,Lutz_2019,floerchinger2026responsetheoryquantumfields,NAKAMURA2025130286,Hayashi_2002}, where the Kubo covariance serves as the fundamental Riemannian metric tensor, with respect to the variations of the working parameter $\lambda$, quantifying the distance between infinitesimally close thermal equilibrium states \cite{Crooks_2007}. Therefore, the KMB scalar product $\langle \mathcal{H} , \mathcal{A} \rangle_{\text{Kubo}}$ is a central quantity because it connects the response of the system to external disturbances with spontaneous fluctuations in equilibrium, according to the fluctuation-dissipation theorem \cite{Lutz_2019,Shitara_2016}.

From a linear response theory, in the particular case where $\mathcal{A} = \mathcal{H}$, the term $\langle \mathcal{H} ; \mathcal{H} \rangle_{\text{Kubo}} = \langle(\Delta\Hcal)^{2}\rangle$ defines the thermal stability metric, in which the variance serves as a criterion for identifying physically regular solutions when the system operates nearby singular regions \cite{ai2026coupled,Miller_2025}. Since $\langle \mathcal{H} ; \mathcal{H} \rangle_{\text{Kubo}} = k_B T^2 C_\lambda$, where $C_\lambda$ is the heat cpacity, this metric will be directly connected with the fact that the specific heat is intrinsically linked to the presence of quantum correlations and the manifestation of quantum phase transitions \cite{singh2013experimental,PhysRevLett.105.095702,CEJNAR2017984,PhysRevB.78.064108,stamatova2025complexheatcapacitywitness}. If this value is high, the system is capable of absorbing a substantial amount of energy while exhibiting only a small change in temperature, which reflects in a high heat capacity.

On the other hand, by choosing the observable 
\begin{align}
    \Acal = \frac{d \Hcal (\lambda)}{d \lambda},
\end{align}
and subttuting Eq. \eqref{eq:kubo_main} on \eqref{eq:mx}, one can obtain the Maxwell relation in terms of Kubo's Covariance:
\begin{equation}\label{eq:mx_kubo}
\left(\frac{\partial S}{\partial \lambda}\right)_T= -\frac{1}{k_B T^2} \Big{\langle} \mathcal{H} , \frac{d \Hcal (\lambda)}{d \lambda} \Big{\rangle}_{\text{Kubo}}.
\end{equation}
where, in this form, the Kubo Covariance ${\langle} \mathcal{H} , ({d \Hcal }/{d \lambda}) {\rangle}_{Kubo}$ gives a measure of the correlation between total energy and the rate of change of the Hamiltonian due to the variation of the parameter $\lambda$.  In this case, the term $(k_BT^{2})^{-1}$ in Eq. \eqref{eq:mx_kubo} {establishes the temperature dependence of the connection between the equilibrium covariance and the caloric response. However, it is important to note the resulting behavior cannot be determined from this factor alone, since the covariance also depends explicitly on temperature through the thermal populations. In particular, this term indicate that at low temperatures, the caloric response becomes sensitive to the structure of the low-energy spectrum and to the variation of the energy gaps under the external control parameter. Consequently, the enhancement or suppression
of the entropy variation depends on the microscopic Hamiltonian and cannot be attributed solely to the presence of noncommuting
operators.}

Physically, this representation for the Maxwell relation of the Helmholtz free energy can be interpreted as an alternative form for describing the entropy variation of integrable or quasi-integrable systems, which can be applied within the context of Generalized Gibbs Ensembles (GGEs) and the structure of the free energy flows it describes \cite{Doyon_2021}. This result corroborates recent literature of quantum statistical mechanics, showing that the free energy structure in many-body systems is dictated by the Kubo–Martin–Schwinger (KMS) relation \cite{Doyon_2021}. In this context, in integrable systems, where thermalization follows a GGE, the response of thermodynamic potentials to variations in the work parameters $\lambda$, Eq. \eqref{eq:dF3}, must be expressed via Kubo correlations to preserve the integrability and flow structure of the system. Therefore, following this line of thought, Eq. \eqref{eq:mx_kubo} is a representation consistent with the imaginary-time propagator structure that governs the thermal correlations of these systems. 

{

\subsubsection*{Spectral Origin of the Caloric Response}

In order to advance the understanding of the Quantum Caloric Effect (proposed in reference \cite{cruz_quantum_2025}) through the physical meaning of the Maxwell relation expressed in Eq.~\eqref{eq:mx_kubo}, it is useful to consider the equilibrium caloric response in the instantaneous energy eigenbasis of the Hamiltonian. For the instantaneous eigenbasis $H|n\rangle=E_n|n\rangle$, with populations $p_n=e^{-\beta E_n}/Z$, the mixed Kubo correlation between the total Hamiltonian and the operator $\Acal=\partial  \Hcal/\partial\lambda$ reduces to
\begin{align}
\langle \Hcal,\Acal\rangle_{\mathrm{Kubo}} = \sum_n p_n(E_n-\langle \Hcal\rangle)\Acal_{nn},
\end{align}
where $\Acal_{nn}=\langle n|\Acal|n\rangle$.

By considering the Hellmann--Feynman theorem \cite{Reis2025} we can identify $A_{nn}=\partial E_n/\partial\lambda$ for nondegenerate energy levels. Consequently, the isothermal entropy derivative can be expressed as
\begin{align}
\left(\frac{\partial S}{\partial\lambda}\right)_T = -\frac{1}{k_BT^2} \sum_n p_n(E_n-\langle \Hcal\rangle) \frac{\partial E_n}{\partial\lambda}.
\label{eq:main_spectral_caloric}
\end{align}

Physically, this expression shows that the caloric response depends on how the thermally occupied energy levels change under a variation of the working parameter. In this regard, the entropy variation is determined by the correlation between the energy
of the system and the generalized force associated with the external control. An important consequence of this representation is that only the energy-diagonal matrix elements of the generalized force contribute explicitly to the mixed Kubo
correlation. Nevertheless, this does not mean that quantum noncommutativity is absent from the caloric response. When the Hamiltonian contains noncommuting contributions, the energy eigenstates generally change with the working parameter, modifying the energy spectrum and its corresponding thermal populations.

In particular, the off-diagonal matrix elements of the generalized force determine the mixing between instantaneous energy eigenstates. These elements contribute to the higher-order parameter dependence of the energy spectrum and appear explicitly in the canonical autocorrelation $\langle \Acal,\Acal\rangle_{\mathrm{Kubo}}$.

The latter quantity generally differs from the ordinary variance of $\Acal$ and determines the isothermal static susceptibility for a Hamiltonian that depends linearly on the working parameter (see Appendix \ref{ap:01}). Therefore, while the mixed Kubo covariance
provides an exact representation of the equilibrium Maxwell relation, the canonical autocorrelation of the generalized force allows us
to identify more explicitly the role of noncommuting fluctuations in the thermodynamic response. This distinction provides the
starting point for the geometrical bound on the caloric effect, which will be developed in Sec.~\ref{sec3}.
}

\subsection{Covariance-Based Caloric Potentials $\Delta S_{iso}$ and $\Delta T_{ad}$}

In the context of the centenary study of caloric effects \cite{Wang2026,Franco2018Magnetocaloric,DEOLIVEIRA201089}, the variation of the entropy in an isthermal process ($\Delta S_{iso}$), and the variation of temperature in an adiabatic process ($\Delta T_{ad}$), are established as the main figures of merit for characterizing the caloric performance of advanced materials. The identification of optimal magnetocaloric materials therefore relies on the appropriate definition and comparison of these quantities \cite{Franco2018Magnetocaloric}.  In the classical scenario, the adiabatic temperature change, $\Delta T_{ad}$, is often regarded as the most intuitive metric \cite{Franco2018Magnetocaloric,DEOLIVEIRA201089}, as it directly quantifies the temperature response of the material upon the adiabatic change of an external parameter (for instance, magnetic fields, electric fields or pressure).

In this regard, by integrating in terms of the working parameter $\lambda$, we obtain the isothermal variation of the entropy as
\begin{equation}\label{eq:DS_kubo}
\Delta S_{iso}= -\frac{1}{k_B T^2} \int_{\lambda_i}^{\lambda_f}\Big{\langle} \mathcal{H} , \frac{d \Hcal (\lambda)}{d \lambda} \Big{\rangle}_{\text{Kubo}}d\lambda.
\end{equation}
Therefore, the isothermal change in entropy corresponds to the accumulation of the Kubo correlation function arising from variations in the external control (working) parameter. 

 In the classical scenario, the adiabatic temperature change, $\Delta T_{ad}$, is often regarded as the most intuitive metric \cite{Franco2018Magnetocaloric,DEOLIVEIRA201089}, as it directly quantifies the temperature response of the material upon the adiabatic change of an external parameter (for instance, magnetic fields, electric fields or pressure).
On the other hand, for an adiabatic process \footnote{Considering $S=S(\lambda,T)$ $$dS = \left(\frac{\partial S}{\partial T}\right)_\lambda\,dT + \left(\frac{\partial S}{\partial \lambda}\right)_T\,d\lambda$$}
\begin{equation}\label{eq:ger} 
\left(\frac{\partial S}{\partial T}\right)_\lambda\,dT = -\left(\frac{\partial S}{\partial \lambda}\right)_T\,d\lambda. 
\end{equation}
From the Covariance-Based form for the Quantum Maxwell Relation expressed in Eq. \eqref{eq:mx_kubo}
{
\begin{align}
\left(\frac{dT}{d\lambda}\right)_S
&=
-\frac{T}{C_\lambda}
\left(\frac{\partial S}{\partial\lambda}
\right)_T
\nonumber\\
&=
\frac{T}
{\langle(\Delta \Hcal)^2\rangle}
\left\langle \Hcal,
\frac{\partial \Hcal}{\partial\lambda}
\right\rangle_{\mathrm{Kubo}}.
\end{align}

This expression provides the differential form of the reversible adiabatic temperature response in terms of the equilibrium correlation between the total Hamiltonian and the generalized-force operator. Since the mixed Kubo correlation reduces to the ordinary covariance, this relation remains exact
for Hamiltonians containing noncommuting contributions.

It is worth emphasizing that both the temperature and the equilibrium  correlations depend on the working parameter along the isentropic trajectory. Consequently, the finite adiabatic temperature variation cannot, in general, be obtained by treating $T$ as a constant during the integration.

The resulting expression is
\begin{align}
\Delta T_{\mathrm{ad}}
&=
\int_{\lambda_i}^{\lambda_f}
d\lambda\,
\frac{
T(\lambda)
\left\langle \Hcal(\lambda),
{\partial \Hcal}/{\partial\lambda}
\right\rangle_{
\mathrm{Kubo};\,\lambda,T(\lambda)}
}{
\left\langle(\Delta \Hcal)^2\right\rangle_{
\lambda,T(\lambda)}
}.
\label{eq:DT_kubo}
\end{align}

Here, $T(\lambda)$ is determined by the condition $S(\lambda,T(\lambda))=S(\lambda_i,T_i)$, which characterizes a reversible isentropic trajectory through equilibrium states \cite{DEOLIVEIRA201089,Franco2018Magnetocaloric,kosogor2023calculation}. Therefore, Eq.~\eqref{eq:DT_kubo} must be evaluated self-consistently along the equilibrium trajectory, provided that $T>0$ and $C_\lambda>0$ \cite{kosogor2023calculation}. In this regard, the resulting expression is consistent with the conventional thermodynamic description of reversible caloric effects \cite{DEOLIVEIRA201089,Franco2018Magnetocaloric}, while extending its covariance-based representation to quantum Hamiltonians with noncommuting contributions.

}

The results expressed on Eqs. \eqref{eq:DS_kubo} and \eqref{eq:DT_kubo} allow us to connect the thermodynamics of a quantum system in equilibrium, based on its entropy variation (for an isothermal process) or temperature variation (for an adiabatic process), directly with the canonical correlations. {In particular, the isothermal entropy variation and the reversible adiabatic temperature change can be expressed in terms of the correlation between the total Hamiltonian and the generalized-force operator, extending the equilibrium Maxwell formulation previously considered by Cruz \textit{et al.} \cite{cruz_quantum_2025}. The proposed representation is is consistent with the canonical-correlation framework of quantum statistical mechanics and linear response theory \cite{kubo1957,Shitara_2016}.} 

\section{Information-geometric bound for the caloric effect}\label{sec3}

From the point of view of information geometry, the KMB canonical correlation
provides a Riemannian metric on the manifold of equilibrium quantum states 
\cite{Hayashi_2002,NAKAMURA2025130286,Shitara_2016}.
In this regard, based on the results presented by Hayashi \onlinecite{Hayashi_2002} an Shitara \& Ueda \onlinecite{Shitara_2016}, we have the roadmap to formalize Quantum Information Geometry for the caloric effect in a system. The central point of this proposed approach lies in the existence of multiple quantum analogs for Fisher Information \cite{Shitara_2016,Lutz_2019,floerchinger2026responsetheoryquantumfields,NAKAMURA2025130286}, unlike the classical case where the corresponding monotone metric is unique \cite{petz1993bogoliubov,petz1994geometry}. In this context, the choice between different generalizations of Fisher Information will depend on how we deal with the non-commutation of the Hamiltonian elements of the system. Consequently, the identification of the appropriate metric is not merely a mathematical choice, but a physical requirement to correctly map the linear response of the system onto the underlying geometry of the state space \cite{floerchinger2026responsetheoryquantumfields}. By establishing this link, we can derive fundamental bounds that constrain the caloric performance based on the intrinsic quantum uncertainty and the non-commutativity of the state.

\subsection{Information Geometric Measure for the Caloric Effect}

In a linear response theory, the static susceptibility of an observable $\mathcal{A}$ with respect to a field $\lambda$ is directly related to the Kubo
canonical autocorrelation $\chi_{\mathcal{A}} = \beta \langle \mathcal{A}, \mathcal{A} \rangle_{Kubo}$. Reference \onlinecite{Hayashi_2002} discusses the KBM metric extensively, while reference \onlinecite{Shitara_2016} connects the Fisher metric to the linear response. Within this framework, the isothermal entropy change $\Delta S_{iso}$, Eq. \eqref{eq:DS_kubo}, can be interpreted as an integrated equilibrium response along a trajectory in the parameter manifold, ruled by the KMB metric. As demonstrated by Shitara \& Ueda \cite{Shitara_2016}, this specific metric belongs to a continuous family of quantum Fisher informations, being uniquely suited to describe the thermodynamic susceptibility $\chi_{\mathcal{A}}$ of non-commuting observables ($[\mathcal{H},\mathcal{A}]\neq 0$). 
Therefore, the canonical-correlation formulation, presented in previous section, allows us to connect the caloric response of a quantum system with its information-geometric measurement. 

In information geometry, the KMB metric is defined by the Hessian of the negative free energy with respect to a natural parameter $\theta = \beta\lambda$ \cite{NAKAMURA2025130286}. By performing a coordinate shift to the physical field $\lambda$, the metric can be rescaled by $\beta^2$, resulting in $\beta^2 \langle \Acal,\Acal \rangle_{Kubo}$. This formulation connects directly to thermodynamic geometry, where the metric is given by the isothermal static susceptibility $\chi_{\Acal}$ (the Hessian of negative free energy), highlighting the fundamental relationship between linear response and the metric structure of the quantum state space. In this regard, we can define a Kubo-Mori Information Metric as
\begin{align}\label{eq:IKMB}
    \mathcal{I}_{KMB}(\lambda, T) = \beta \chi_{\Acal} = \beta^2 \left\langle \Acal , \Acal \right\rangle_{Kubo},
    \end{align}
representing a particular form of quantum Fisher information metric when we use the external field as a generalized coordinate, being simply the susceptibility scaled by $\beta$, preserving the geometric nature of the metric \cite{NAKAMURA2025130286,floerchinger2026responsetheoryquantumfields}.
Based on reference \onlinecite{Shitara_2016}, Quantum Information Geometry measures the sensitivity of the state $\rho(\lambda)$ to small changes in $\lambda$. It includes the effects of delay or dispersion of quantum coherences in imaginary time. In this case, $\mathcal{I}_{KMB}(\lambda, \beta)$ represents the curvature of the free energy with respect to this parameter.
For a system in thermal equilibrium $\rho = e^{-\beta \mathcal{H}}/Z$, the quantum information metric associated with the linear response is the KMB metric. If we vary a working parameter $\lambda$, the metric is defined as the \textit{Kubo Autocovariance} of the perturbative operator $\mathcal{A} = \frac{d\mathcal{H}}{d\lambda}$:
\begin{align}\label{eq:metrica}
\small \mathcal{I}_{KMB}(\lambda, T) =  \beta^2 \left[ \int_0^1 d\alpha \left\langle e^{\alpha\beta \mathcal{H}} \left( \frac{d\mathcal{H}}{d\lambda} \right) e^{-\alpha\beta \mathcal{H}} \left( \frac{d\mathcal{H}}{d\lambda} \right) \right\rangle - \left\langle \frac{d\mathcal{H}}{d\lambda} \right\rangle^2 \right]
\end{align}

Thus, we can establish a relationship between Quantum Information Geometry and the isothermal variation of entropy $\Delta S_{iso}$, Eq. \eqref{eq:DS_kubo}, connecting information geometry with linear response thermodynamics of the caloric effect, {as described by the canonical correlation formalism \cite{petz1994geometry,Shitara_2016}.}
In order to establish the connection between $\Delta S_{iso}$ and $\mathcal{I}_{KMB}$, we need to analyze the term $\left\langle \mathcal{H} , {d\mathcal{H}}/{d\lambda} \right\rangle_{\text{Kubo}}$ in Eq.~\eqref{eq:DS_kubo}. Considering the Hamiltonian as $\mathcal{H}(\lambda) = \mathcal{H}_{\text{int}} + \mathcal{H}_{\text{ext}}(\lambda)$, with the external contribution approximated as $\mathcal{H}_{\text{ext}}(\lambda) \approx \lambda \mathcal{A}$, the derivative with respect to the control parameter $\lambda$ is straightforwardly obtained as ${d\mathcal{H}}/{d\lambda} = \mathcal{A}$, if $\mathcal{A}$ does not depend on $\lambda$.
Using this relation in Eq. \eqref{eq:kubo_main}, we obtain:
\begin{align}\label{eq:kubo_decomp}
\left\langle \mathcal{H} , \frac{d\mathcal{H}}{d\lambda}\right\rangle_{\text{Kubo}} = \left\langle \mathcal{H}_{int} , \frac{d\mathcal{H}}{d\lambda} \right\rangle_{\text{Kubo}} + \lambda \left\langle \frac{d\mathcal{H}}{d\lambda} , \frac{d\mathcal{H}}{d\lambda} \right\rangle_{\text{Kubo}}.
\end{align}

Thus, by substituting Eqs. \eqref{eq:kubo_decomp} and \eqref{eq:IKMB} into the expression for the isothermal entropy variation $\Delta S_{iso}$, Eq. \eqref{eq:DS_kubo}, we obtain the caloric response in terms of the Kubo--Mori
information metric as
\begin{align}\label{eq:DS_geo}
\Delta S_{iso} =& \Delta S_{int} + \Delta S_{geo}\nonumber \\
=& {-\frac{1}{k_B T^2} \int_{\lambda_i}^{\lambda_f} \left\langle \mathcal{H}_{int} , \frac{d\mathcal{H}}{d\lambda} \right\rangle_{\text{Kubo}} d\lambda} \nonumber \\ &- {k_{B}\int_{\lambda_i}^{\lambda_f} \lambda \mathcal{I}_{KMB}(\lambda, T) d\lambda},
\end{align}
where the first term
\begin{align}\label{eq:DS_int}
\Delta S_{int} = {-\frac{1}{k_B T^2} \int_{\lambda_i}^{\lambda_f} \left\langle \mathcal{H}_{int} , \frac{d\mathcal{H}}{d\lambda} \right\rangle_{\text{Kubo}} d\lambda}
\end{align}
corresponds to the caloric response of the system arising from internal correlations, such as the presence of exchange interactions that do not depend explicitly on the magnitude of the external control parameter $\lambda$. This contribution quantifies the entropy variation associated with the reorganization of the internal structure of the system. Consequently, it may be interpreted as the canonical response in the framework of conventional statistical thermodynamics, in which the interaction energy $\mathcal{H}_{int}$ either opposes or enhances the ordering induced by variations of the work parameter $\lambda$. {Since $[\mathcal{H}_{int},\mathcal{A}]\neq 0$, the mixed correlation in Eq. \eqref{eq:DS_int} contain a nontrivial imaginary-time structure. Therefore, it cannot be identified with a purely classical contribution to the entropy variation \cite{Shitara_2016}.
}

On the other hand, the second term in \eqref{eq:DS_geo},
\begin{align}
\Delta S_{geo} = -k_{B} \int_{\lambda_i}^{\lambda_f} \lambda \,\mathcal{I}_{KMB}(\lambda, T)\, d\lambda,
\end{align}
represents the contribution associated with the KMB information metric $\mathcal{I}_{KMB}$. {This result advances the literature of caloric effects, since this metric characterizes the local
sensitivity of the equilibrium Gibbs state to changes in the working
parameter and is directly related to the static susceptibility
\cite{petz1994geometry,Shitara_2016}, connecting the caloric response with a measurement of the susceptibility of the system.} 

In this context, { in regions where $\mathcal{I}_{KMB}$ attains large values (for instance, in the vicinity of a quantum critical point under appropriate conditions), a small variation in $\lambda$ can generate a substantial modification in the equilibrium state \cite{NAKAMURA2025130286}. In this regime, the information metric is directly related to the canonical autocorrelation of the generalized-force operator and its static susceptibility \cite{Doyon_2021}. Thus, a quantum system characterized by a pronounced $\mathcal{I}_{KMB}$ metric exhibits an enhanced local sensitivity to variations of the working parameter.}


Therefore, the decomposition of the isothermal entropy change into a component $\Delta S_{geo}$ determined by the KMB metric $\mathcal{I}_{KMB}$ enables a reformulation of the caloric effect in terms of a contribution weighted
by the KMB metric, establishing a connection between the equilibrium caloric response and quantum information geometry. {However, it is important to note that the separation of the isothermal entropy variation in Eq. \eqref{eq:DS_geo} is an algebraic decomposition of the equilibrium caloric response of the system, rather than distinction between classical and quantum contributions. On the other hand,  the positivity of the canonical correlation allow us to establish a bound on the equilibrium caloric response of the system.}

\subsection{Quantumness of the Caloric Effect}

In the quantum regime, equilibrium fluctuations of an observable cannot, in general, be described solely by its ordinary statistical variance \cite{Hayashi_2002,floerchinger2026responsetheoryquantumfields,Lutz_2019}. In this context, quantum information geometry provides a framework for characterizing the sensitivity of equilibrium states to variations of external parameters
\cite{Hayashi_2002,petz1994geometry}.
Among the different quantum information metrics, the Kubo--Mori--Bogoliubov (KMB) metric is particularly relevant to the present formulation because it is directly connected to the canonical autocorrelation of the generalized-force operator and the isothermal static susceptibility \cite{Shitara_2016,petz1994geometry}.

For a quantum system in thermal equilibrium, the KMB information metric associated with the generalized-force operator $\Acal=\partial_\lambda\Hcal$ is given by $\mathcal I_{\mathrm{KMB}}(\lambda,T) =\beta^2\langle\Acal,\Acal\rangle_{\mathrm{Kubo}}$. Unlike the ordinary statistical variance, the canonical autocorrelation incorporates the noncommutativity between the generalized-force operator and the equilibrium density matrix through an integration over imaginary time. An important property of this canonical correlation is that  the KMB information metric obeys
\begin{align}
0\leq\mathcal I_{\mathrm{KMB}}(\lambda,T)
\leq\beta^2
\operatorname{Var}_{\rho_\beta}(\Acal),
\label{eq:diffetence}
\end{align}
where equality in the upper bound is established when $[\Hcal,\Acal]=0$. Thus, if the system were purely classical ($[{\rho}, \mathcal{A}] = 0$), the metric will be proportional to the statistical variance.
 {The  noncommutativity between the state of the system ${\rho}$ and the observable $\mathcal{A}$ ($[{\rho}, \mathcal{A}] \neq 0$) leads to distinctions between  the Fischer metrics, since the system has fluctuations that the classical linear response theory (based on static probabilities) fails to capture \cite{Shitara_2016}.}

Thus, the difference between the ordinary variance and the Kubo canonical autocorrelation is directly related to the quantum variance introduced by
Fr\'erot and Roscilde \cite{Frerot_2016},
which characterizes the contribution of noncommuting equilibrium fluctuations that is not contained in the canonical autocorrelation. Therefore, while the ordinary variance accounts for the total equilibrium fluctuations of the generalized-force operator, the KMB metric characterizes the corresponding canonical fluctuations associated with the static thermodynamic response.
In this context, the difference between these quantities provides a way to characterize the relative contribution of noncommuting fluctuations to the generalized-force variance.

Consequently, the disparity between {the Kubo-based response $\mathcal I_{\mathrm{KMB}}$ and the ordinary variance $\beta^2\langle(\Delta\mathcal A)^2\rangle$, expressed in Eq. \eqref{eq:diffetence}, provides a formal measure of noncommuting equilibrium fluctuations, giving us a formal way to measure of the quantumness of the caloric effect. The difference $\Delta\mathcal{I}(\lambda, T) = \beta^2 \langle (\Delta \mathcal{A})^2 \rangle- \mathcal{I}_{KMB}(\lambda, T)$ between these metrics will be {is exactly related to the quantum variance through $\Delta\mathcal I(\lambda,T)=\beta^2\operatorname{Var}_Q(\mathcal A)$, established by Frérot and Roscilde (see Appendix \ref{ap:01}) \cite{Frerot_2016}, where $\operatorname{Var}_Q(\mathcal A)=\operatorname{Var}(\mathcal A)-\langle\mathcal A,\mathcal A\rangle_{\mathrm{Kubo}}$}.
This quantity provides the necessary connection between the covariance-based caloric relations, presented in this section, and a information-geometric bound for the caloric response of the quantum system in thermal equilibrium.}
In this context, {we can use this difference to quantify the fraction of the generalized-force variance associated with noncommuting equilibrium fluctuations.}

Thus, we can introduce the concept of \textit{Relative Quantum Variance (RQV)} $\Qcal$ for the Caloric Effect, {defined as the normalized quantum variance of the generalized force,}
\begin{align}\label{eq:quantumness}
\Qcal(\lambda, T) = \frac{\Delta\mathcal{I}(\lambda, T)}{\beta^2\operatorname{Var} \left(\frac{d\mathcal{H}}{d\lambda}\right)} =1-\frac{\mathcal{I}_{KMB}}{\beta^2\operatorname{Var} \left(\frac{d\mathcal{H}}{d\lambda}\right)},
\end{align}
where $\langle (\Delta \mathcal{A})^2 \rangle=\operatorname{Var} \left({d\mathcal{H}}/{d\lambda}\right)$. Since {$\mathcal I_{\mathrm{KMB}}\leq\beta^2\operatorname{Var}(d\mathcal H/d\lambda)$, then $0\leq Q(\lambda,T)\leq1$, provided that $\operatorname{Var}(d\mathcal H/d\lambda)>0$,} with the equality being established {if the generalized-force operator commutes with the equilibrium density matrix.} While  $\operatorname{Var} \left({d\mathcal{H}}/{d\lambda}\right)$ represents the total statistical uncertainty of ${d\mathcal{H}}/{d\lambda}$ at thermal equilibrium, the metric $\mathcal{I}_{KMB}$ filters this uncertainty through the Kubo integral, retaining only the component that effectively participates in the caloric response of the system. Therefore, the coefficient $\Qcal$ corresponds to the measure of the deviation of the {normalized difference between ordinary fluctuations and the canonical covariance}, contrasting the stationary statistical estimate, $\operatorname{Var} \left({d\mathcal{H}}/{d\lambda}\right)$, with the correlation integrated in imaginary time, associated with the effective Kubo variance $\mathcal{I}_{KMB}$.

\subsection{An Uncertainty Relation for the Caloric Effect}

On the other hand, an interesting result that emerges  concerning the influence of the Kubo correlation on the variation of entropy in an isothermal process and the variation of temperature in an adiabatic process, is the possibility of formulating an upper bound for {the equilibrium caloric response} in the form of a quantum–uncertainty-like relation. This bound constrains textcolor{blue}{correlations between the energy and the generalized-force operator, thereby establishing an upper limit on the magnitude of the equilibrium entropy response. The emerging inequality related to the difference between the  KMB metric and the statistical variance, Eq. \eqref{eq:diffetence},  follows from the positivity of the Kubo canonical correlation and the Cauchy--Schwarz inequality. In this regard, since the caloric effcts can arise directly from the geometric properties of the states, as demonstrated above in Eq. \eqref{eq:DS_geo}, the RQV $\Qcal$, defined in Eq. \eqref{eq:quantumness}, can be employed to formulate a fundamental bound on the heat potential of a quantum system. 
In this formulations, coefficient $\Qcal$ characterizes the reduction of the canonical autocorrelation relative to the ordinary variance, while the actual entropy variation is determined by the mixed energy--generalized-force correlation according to Maxwell's relation, Eq.~\eqref{eq:DS_kubo}.


To construct the fundamental limit for the quantum caloric effect in terms of an uncertainty relation, we will use the structure of information geometry and the linear response theory described in the works of Shitara and Ueda \cite{Shitara_2016} and Hayashi \cite{Hayashi_2002}. The starting point is the formulation of the quantum Maxwell relation based on Kubo Covariance, Eq. \eqref{eq:kubo_main}. For a system in thermal equilibrium, the variation of entropy S with respect to the control parameter $\lambda$ (isothermal caloric potential) is given by Eq \eqref{eq:DS_kubo}. Since Kubo Covariance defines a scalar product in the state space (KMB metric), it must satisfy the Cauchy-Schwarz inequality \cite{PETZ199681,NAKAMURA2025130286,Wigner-Yanase-Uncertainty} 
\begin{align}
    |\langle \Hcal, \Acal \rangle_{\text{Kubo}}|^2 \leq \langle (\Delta \Hcal)^2 \rangle_{\text{Kubo}} \langle (\Delta \Acal)^2 \rangle_{\text{Kubo}},
\end{align}
in which energy fluctuations are fundamentally linked to the heat capacity: $\langle (\Delta \Hcal)^2 \rangle_{\text{Kubo}} = k_B T^2 C_\lambda$ and the fluctuations of the generalized force are associated with the KMB information metric: $\langle\mathcal A,\mathcal A\rangle_{\mathrm{Kubo}}=\beta^{-2}\mathcal I_{\mathrm{KMB}}=\operatorname{Var}(\mathcal A)(1-\mathcal Q)$.

Substituting these into the Maxwell relation, Eq. \eqref{eq:mx_kubo}, we obtain:
\begin{equation}
\left( \frac{\partial S}{\partial \lambda} \right)_T^2 \leq k_B C_\lambda \mathcal{I}_{KMB}(\lambda, T).
\end{equation}

Considering the relation $\mathcal{I}_{\text{KMB}}(\lambda, T) = \beta^2 \langle (\Delta \mathcal{A})^2 \rangle - \Delta \mathcal{I}$, the the quantum variance accounts for the difference between ordinary variance and canonical autocorrelation. Combining the previous results and employing the RQV, Eq.  \eqref{eq:quantumness}, we obtain an upper bound for the equilibrium caloric response:
\begin{equation}\label{eq:mx_un}
\left( \frac{\partial S}{\partial \lambda} \right)_T^2 \leq  \frac{C_\lambda}{k_BT^2}  \operatorname{Var} \left(\frac{d\mathcal{H}}{d\lambda}\right) (1 - \mathcal{Q})
\end{equation}

In this regard, the magnitude of the equilibrium caloric response will be restricted by the product of energy fluctuations (heat capacity $C_\lambda$) and the fluctuations of the generalized-force operator $\operatorname{Var}(d\mathcal H/d\lambda)$. Thus, we can establish a \textit{Geometrical Constraint for the Caloric Effect} as follows:
\begin{equation}\label{eq:DS_un}
    \vert \Delta S_{iso}\vert \leq \int_{\lambda_i}^{\lambda_f} \sqrt{\frac{C_\lambda}{k_BT^2}  \operatorname{Var} \left(\frac{d\mathcal{H}}{d\lambda}\right) (1 - \mathcal{Q})} \, d\lambda
\end{equation}

The RQV ($\Qcal$) effectively operates as a reduction factor for the upper bound of the caloric response. For fixed heat capacity and generalized-force variance, an increase in $\Qcal$ reduces this upper bound, although it does not necessarily imply a corresponding reduction in the actual caloric response. The caloric potential attains the upper bound only when the centered energy and generalized-force operators are proportional in the Kubo canonical-correlation inner product. Therefore, $\Qcal=0$ alone does not guarantee saturation of the inequality. The total isothermal equilibrium entropy change is thus limited by the integral involving the heat capacity and the KMB information metric. This result demonstrates that canonical correlations impose an equilibrium constraint on the magnitude of the caloric response, without directly establishing a limit on the efficiency or heat exchange of a complete refrigeration cycle.

\section{Applications}

In this section, we demonstrate the application of the previous results to the caloric effect of an analytically solvable two-level system. We first calculate the equilibrium entropy and the canonical fluctuations of the generalized force. We then compare the exact isothermal entropy variation with the information-geometric bound
obtained in Sec.~\ref{sec3}, and recover the commuting limit and the reversible isentropic temperature change. This simple model allows us to test the inequality without introducing additional many-body
approximations.

\subsection{Analytical Two-Level Model}\label{sec:two_level}

Let us consider a spin-$1/2$ system with transverse mixing in two perpendicular magnetic-field components, such as an electron localized in a semiconductor quantum dot \cite{PhysRevB.60.15398}, described by the Hamiltonian
\begin{equation}\label{eq:qubit_hamiltonian}
  \mathcal{H}(h)=-\Delta\sigma_x-h\sigma_z,
\end{equation}
where $\sigma_{x,z}$ are the Pauli matrices, $\Delta= g\mu_BB_x/2$ represents the Zeeman coupling to a fixed transverse magnetic field, while $h=g\mu_BB_z/2$ represents the working parameter associated with a variable longitudinal magnetic field \cite{PhysRevB.60.15398,RevModPhys.59.1}.The energy eigenvalues are $E_\pm=\pm\varepsilon$, with
\begin{equation}\label{eq:qubit_epsilon}
  \varepsilon(h)=\sqrt{\Delta^2+h^2},
\end{equation}
The energy gap is $\Delta E= E_+-E_-=2\varepsilon(h)$, at $h=0$, the states remain separated by $2\Delta$. Fig. \ref{fig:avoided_crossing} shows the  energy spectrum of Eq.~\eqref{eq:qubit_hamiltonian}. As can be seen, the transverse coupling $\Delta$ prevents the crossing of the energy levels, producing a minimum energy gap of $2\Delta$ at $h=0$. This behavior arises from the noncommutativity between the transverse and longitudinal contributions to the Hamiltonian, $[\sigma_x,\sigma_z]\neq0$. 
\begin{figure}[t]
    \centering
    \includegraphics[width=\columnwidth]{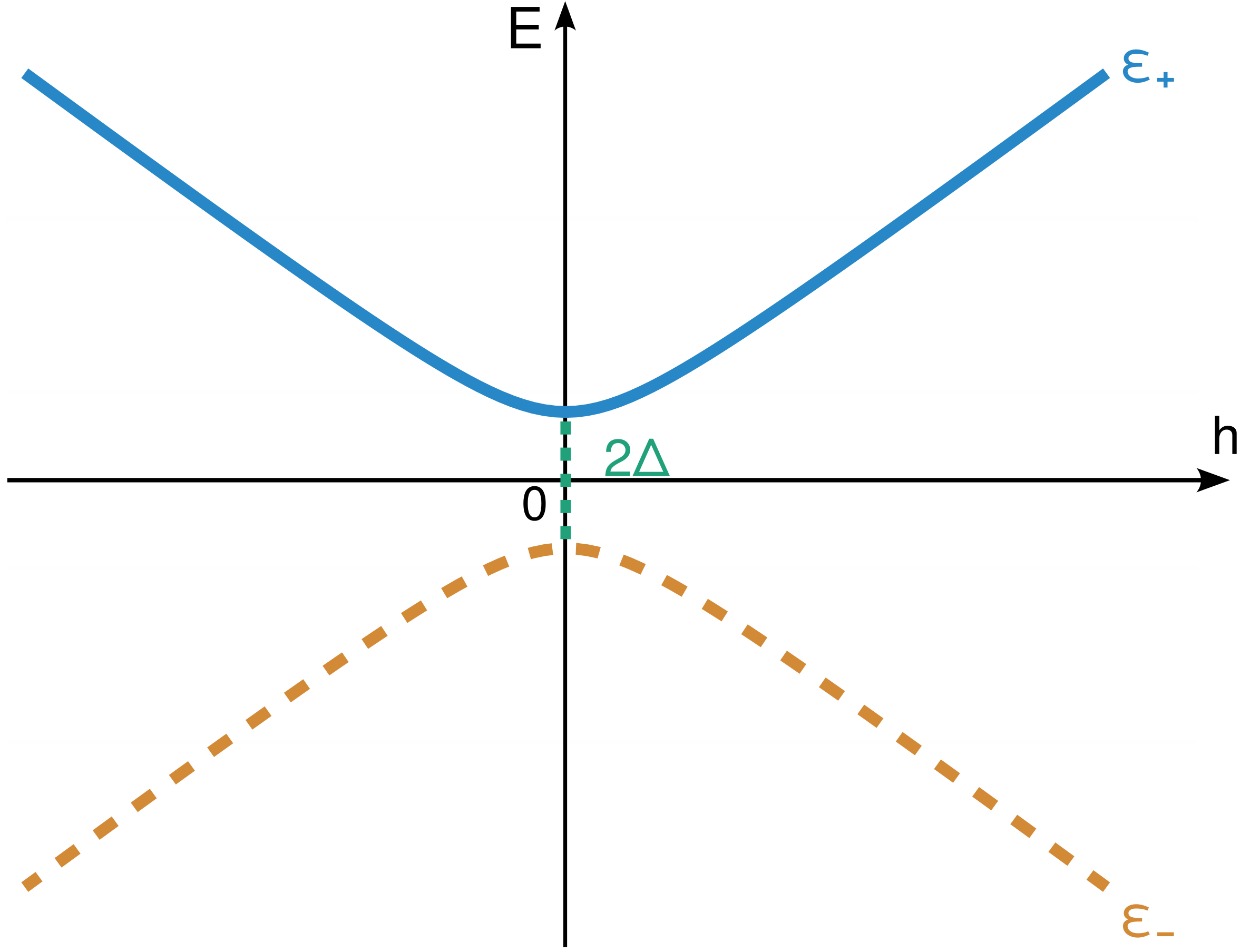}
    \caption{\justifying Energy spectrum of the two-level system described by Eq.~\eqref{eq:qubit_hamiltonian}. The transverse coupling $\Delta$ produces an avoided level crossing at $h=0$, where the minimum energy gap is $2\Delta$. In the absence of transverse coupling ($\Delta=0$), the energy levels cross at $h=0$.}
    \label{fig:avoided_crossing}
\end{figure}
Consequently, variations in the external field $h$ modify both the energy spectrum and the equilibrium populations of the system, affecting its thermodynamic properties. In this context, the model provides the necessary analytical framework to investigate how noncommuting fluctuations influence the KMB information metric and the corresponding bound on the equilibrium caloric response described in last section.

In this regard, for a system in thermal equilibrium, the partition function and the density operator at thermal equilibrium are given by
\begin{align}
  Z&=2\cosh x,\label{eq:qubit_Z}\\
  \rho&=\frac{1}{2}\left[\mathbb{I}+
  \frac{\tanh x}{\varepsilon}
  (\Delta\sigma_x+h\sigma_z)\right]~,\label{eq:qubit_rho}
\end{align}
where $x=\beta\varepsilon$.

Consequently, the entropy and the heat capacity at fixed field read
\begin{align}
 S&=k_B\left[\ln(2\cosh x)-x\tanh x\right],
 \label{eq:qubit_entropy}\\
 C_h&=k_B x^2\operatorname{sech}^2x.
 \label{eq:qubit_heatcap}
\end{align}

To characterize the information-geometric response, we consider the
fluctuations of the generalized-force operator $\mathcal{A}$.
Its thermal expectation value and ordinary variance are
\begin{align}
 \langle\mathcal{A}\rangle&=-\frac{h}{\varepsilon}\tanh x,
 \label{eq:qubit_force}\\
 \operatorname{Var}(\mathcal{A})
 &=1-\frac{h^2}{\varepsilon^2}\tanh^2x.
 \label{eq:qubit_force_var}
\end{align}
Using the Kubo canonical correlation defined in Sec.~II, we obtain
 the KMB information metric introduced in Eq.~\eqref{eq:metrica} as
\begin{equation}\label{eq:qubit_IKMB}
 \mathcal{I}_{\mathrm{KMB}}
 =\beta^2\left[
 \frac{h^2}{\varepsilon^2}\operatorname{sech}^2x
 +\frac{\Delta^2}{\varepsilon^2}\frac{\tanh x}{x}
 \right].
\end{equation}
It is worth to highlight that, the second term reflects the noncommuting component of the generalized-force fluctuations, in agreement with the canonical
response formalism \cite{petz1994geometry}. 

Figure~\ref{fig:kmb_qubit} shows the dependence of the KMB
metric, Eq. \eqref{eq:qubit_IKMB}, for different values of the longitudinal and transverse fields.  As can be seen in Fig.~\ref{fig:kmb_qubit}(a), the metric reaches its maximum normalized value in the limit $\beta h,\beta\Delta\rightarrow0$.
This behavior results from the competition between the two contributions in Eq.~\eqref{eq:qubit_IKMB}. Increasing
$\Delta$ reduces the population contribution to the metric,
while the off-diagonal contribution partially compensates
for this reduction. 
\begin{figure}[t]
    \centering
    \begin{minipage}[c]{\columnwidth}
        \centering
        \includegraphics[width=\columnwidth]{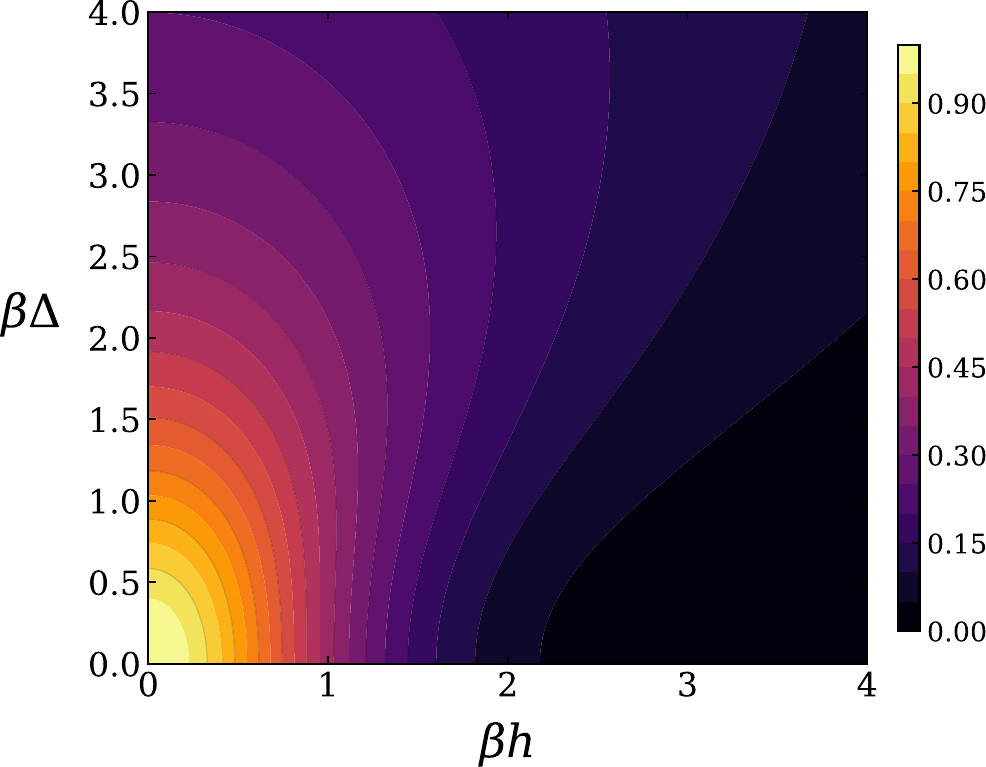}
        \par (a)
    \end{minipage}
    \\
    \begin{minipage}[c]{\columnwidth}
        \centering
        \includegraphics[width=\columnwidth]{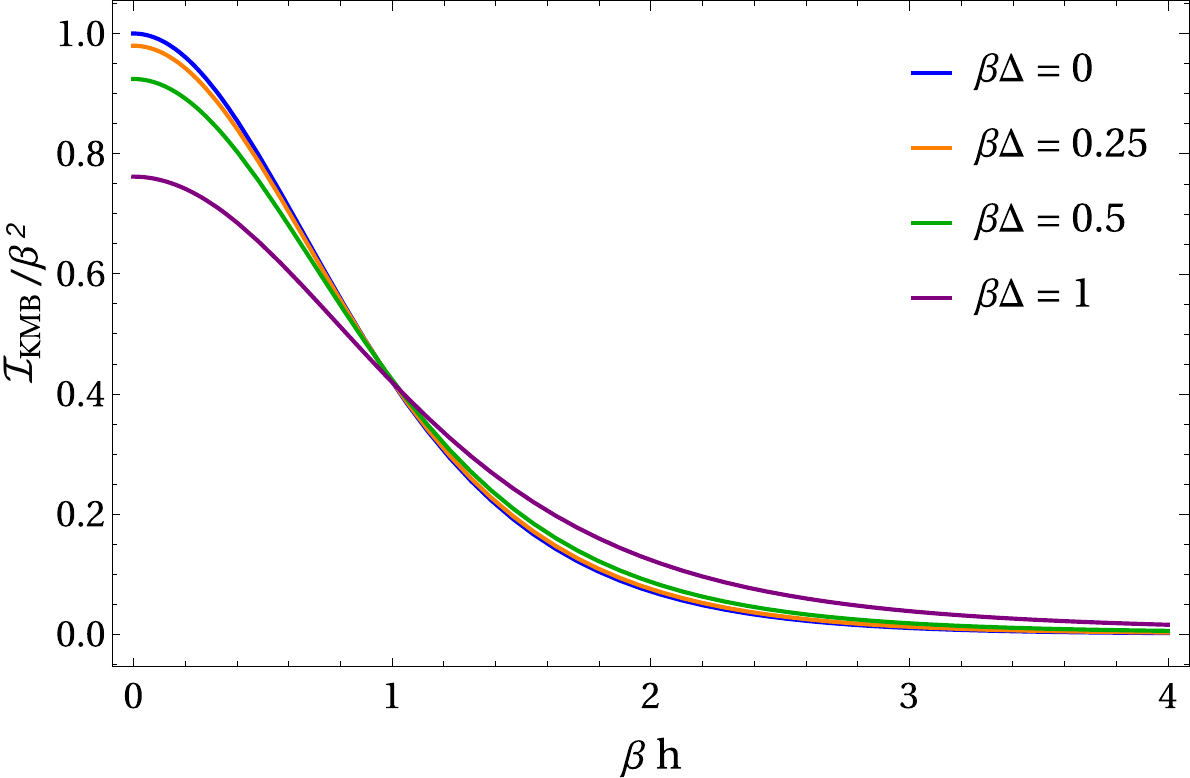}
        \par (b)
    \end{minipage}

    \caption{\justifying
    Dimensionless KMB
    information metric, $\mathcal I_{\mathrm{KMB}}/\beta^2$,
    for the two-level system with transverse
    and longitudinal fields.
    (a) Two-dimensional contour plot of the KMB
    metric as a function of the dimensionless
    longitudinal field $\beta h$ and transverse
    coupling $\beta\Delta$.
    (b) KMB metric as a function of $\beta h$
    for different values of $\beta\Delta$.
    In the limit $\beta h,\beta\Delta\rightarrow0$,
    the metric approaches unity, corresponding
    to the maximum normalized equilibrium
    susceptibility. Increasing the transverse
    coupling suppresses the zero-field metric.}
    \label{fig:kmb_qubit}
\end{figure}

Furthermore, in the limit $\beta h,\beta\Delta\rightarrow0$, the dimensionless metric approaches unity, corresponding to its maximum value for the normalized qubit. In this regime, the energy splitting vanishes, and the equilibrium state approaches the maximally mixed state, $\rho_\beta=\mathbb I/2$. Consequently, the Kubo covariance of the generalized force coincides with its ordinary variance, yielding $\beta^{-2}\mathcal I_{\mathrm{KMB}}=1$ \cite{petz1993bogoliubov,petz1994geometry}.
This limit also corresponds to the Curie-like
longitudinal susceptibility, $\chi_h\simeq\beta$
\cite{reis2013fundamentals}. At zero longitudinal field,
increasing the transverse coupling reduces the metric
according to
$\mathcal I_{\mathrm{KMB}}/\beta^{2}
=\tanh(\beta\Delta)/(\beta\Delta)$.

\subsection{Caloric Response and Information-Geometric Bound}
\label{sec:qubit_caloric_bound}

The RQV introduced in Sec.~III(B) reads
\begin{equation}\label{eq:qubit_Q}
 \Qcal =1-\frac{
 \dfrac{h^2}{\varepsilon^2}\operatorname{sech}^2x
 +\dfrac{\Delta^2}{\varepsilon^2}\dfrac{\tanh x}{x}
 }{
 1-\dfrac{h^2}{\varepsilon^2}\tanh^2x
 }.
\end{equation}

\begin{figure}[t]
    \centering
    \begin{minipage}[c]{\columnwidth}
        \centering
        \includegraphics[width=\columnwidth]{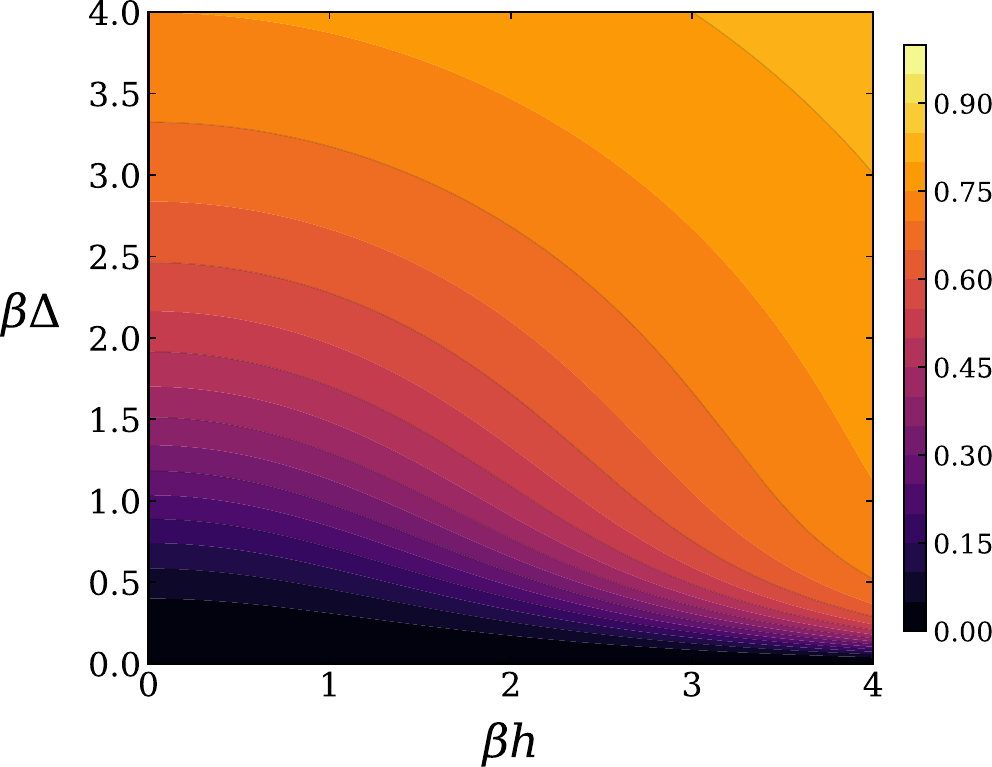}
        \par (a)
    \end{minipage}
   \\
    \begin{minipage}[c]{\columnwidth}
        \centering
        \includegraphics[width=\columnwidth]{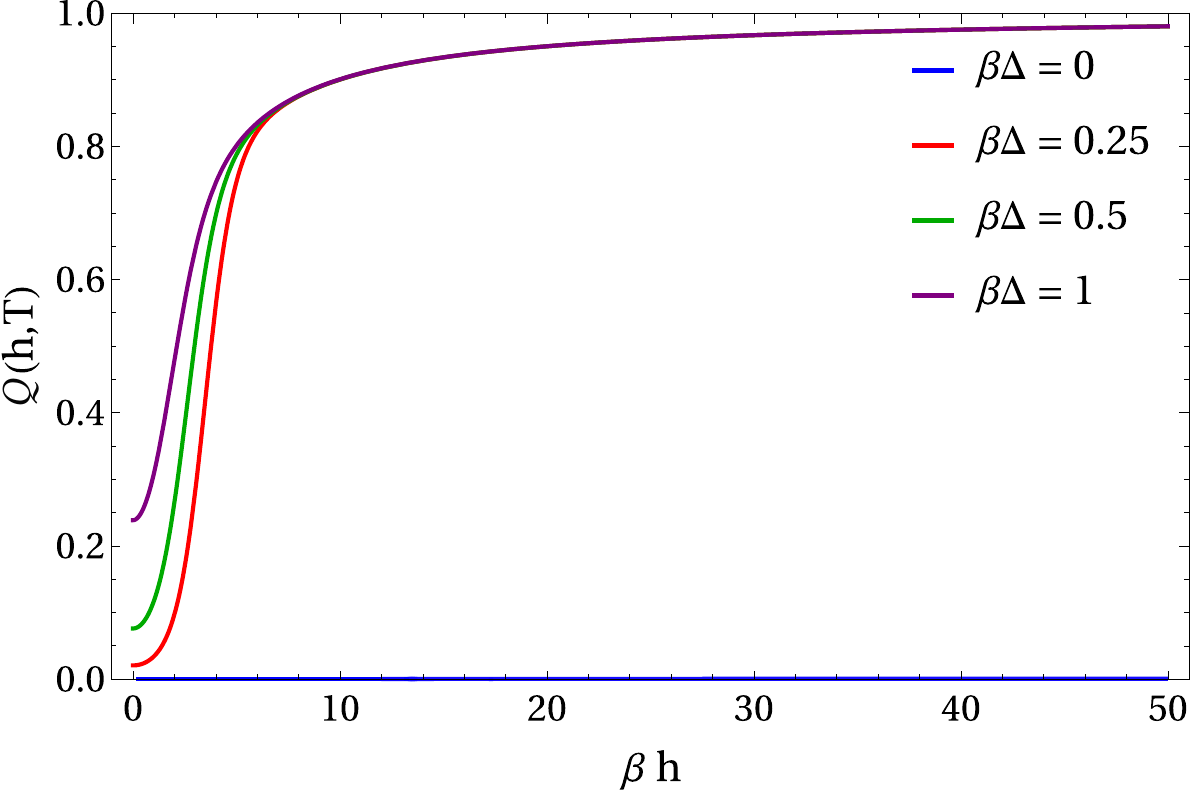}
        \par (b)
    \end{minipage}

    \caption{\justifying
    Relative quantum variance, $\mathcal Q$, for the
    two-level system with transverse and longitudinal
    fields.
    (a) Two-dimensional contour plot of RQV, Eq. \eqref{eq:qubit_Q},
    as a function of the dimensionless longitudinal
    field $\beta h$ and transverse coupling
    $\beta\Delta$.
    (b) RQV as a function
    of $\beta h$ for different values of $\beta\Delta$.
    In the commuting limit, $\Delta=0$, the
    relative quantum variance vanishes identically.
    For finite transverse coupling, $\mathcal Q$
    increases with the longitudinal field and
    approaches unity in the strong-field regime.
    This behavior reflects the suppression of
    thermal fluctuations relative to the
    noncommuting contribution to the
    generalized-force variance.}
    \label{fig:relative_quantum_variance}
\end{figure}

Figure~\ref{fig:relative_quantum_variance} shows the relative quantum variance, $\mathcal Q$, for different values of the longitudinal and transverse fields. This quantity represents the fraction of the generalized-force fluctuations associated with the difference between the ordinary variance and the Kubo covariance, following the quantum-variance framework intoduced in reference Ref.~\cite{Frerot_2016}. In the absence of transverse coupling, $\Delta=0$, the Hamiltonian commutes with the generalized force, $[\mathcal H,\partial\mathcal H/\partial \lambda]=0$. Consequently, the Kubo covariance coincides with the ordinary variance, yielding $\mathcal Q =0$ for all finite fields. For nonzero values of the transverse field $\Delta$, the noncommutativity between the Hamiltonian and the generalized force produces a finite quantum contribution, which increases relative to the total variance as the longitudinal field grows. Interestingly, all curves with $\Delta>0$ approach unity in the strong longitudinal field regime $h\gg\Delta$. This behavior does not imply an increase in the absolute magnitude of quantum fluctuations. Rather, the thermal contribution becomes exponentially suppressed, whereas the quantum variance decreases algebraically, making the latter dominant in relative terms. Therefore, $\mathcal Q$ characterizes the relative contribution of quantum fluctuations to the generalized-force variance.

From Eq.~\eqref{eq:qubit_entropy}, the exact isothermal entropy
derivative is
\begin{equation}\label{eq:qubit_entropy_deriv}
 \left(\frac{\partial S}{\partial h}\right)_T
 =-k_B\beta^2 h\operatorname{sech}^2x.
\end{equation}
This result also follows from the Maxwell relation in Sec.~II.
Therefore, the exact analytical solution for the isothermal variation of the entropy, Eq. \eqref{eq:DS_kubo} is 
\begin{align}
\begin{aligned}
\Delta S_{\mathrm{iso}}
=k_B\bigg[
&\ln\left(\frac{\cosh x_f}{\cosh x_i}\right)\\
&-x_f\tanh x_f+x_i\tanh x_i
\bigg].
\end{aligned}
\end{align}
This result is equivalent to the equilibrium entropy difference,
$\Delta S_{\mathrm{iso}}=S(h,\Delta,T)-S(0,\Delta,T)$, obtained from Eq. \eqref{eq:qubit_entropy}. By considering $h_i=0$ and $h_f=h$ we obtain
\begin{align}
\Delta S_{\mathrm{iso}}
= k_B\Bigg[
&\ln\left(
\frac{\cosh\left(\beta\sqrt{h^2+\Delta^2}\right)}
{\cosh(\beta\Delta)}
\right)
\nonumber\\
&-\beta\sqrt{h^2+\Delta^2}
\tanh\left(\beta\sqrt{h^2+\Delta^2}\right)
\nonumber\\
&+\beta\Delta\tanh(\beta\Delta)
\Bigg],
\label{eq:DS_iso_exact}
\end{align}

The analytical expression for the isothermal entropy change allows us to examine the role of the transverse field in the entropy change. In the commuting limit, $\Delta=0$, the Hamiltonian is diagonal in the eigenbasis of the generalized force, and Eq. \eqref{eq:DS_iso_exact} reduces to
\begin{align}\label{comutingDS}
\Delta S_{\mathrm{iso}}
=k_B\left[\ln\cosh(\beta h)-\beta h\tanh(\beta h)\right].
\end{align}

In this configuration, the two energy levels are degenerate for $h=0$, and the equilibrium state is maximally mixed, with entropy $S(0,T)=k_B\ln 2$. Increasing the longitudinal field lifts this degeneracy and progressively polarizes the qubit, reducing its equilibrium entropy. In the strong-field limit, $\beta h\gg1$, the entropy change approaches $\Delta S_{\mathrm{iso}}=-k_B\ln 2$, corresponding to the complete removal of the initial entropy.
Conversely, for finite transverse coupling, $\Delta>0$, the energy levels are already separated at zero longitudinal field by an energy gap $2\Delta$, as depicted in Figure \ref{fig:avoided_crossing}. Consequently, the initial equilibrium state is no longer maximally mixed, and its entropy is smaller than $k_B\ln 2$. In this case, the strong-field limit $\beta h\gg1$ leads to
\begin{align}
\lim_{\beta h\gg1}\Delta S_{\mathrm{iso}}
=-k_B\left[\ln(2\cosh(\beta\Delta))
-\beta\Delta\tanh(\beta\Delta)\right].
\end{align}
Therefore, the maximum entropy reduction is determined by the initial thermal entropy, which decreases as the transverse field increases. Moreover, since $\partial S/\partial h=-k_B\beta^2h\operatorname{sech}^2x\leq0$ for $h\geq0$, the entropy change remains nonpositive throughout the isothermal field variation. These results show that the transverse field reduces the available entropy change by partially lifting the zero-field degeneracy, even before the longitudinal field is applied.

In the following, from  Eq. \eqref{eq:qubit_Q} the local information-geometric bound derived in Eq. \eqref{eq:DS_un} takes the form
\begin{align}
|\Delta S_{\mathrm{iso}}|\leq \Delta \mathcal B,
 \end{align}
 where
 \begin{align}
  \Delta \mathcal \Bcal &=\int_0^h
\sqrt{k_B C_{h'}\mathcal I_{\mathrm{KMB}}(h',T)}\,dh'\nonumber\\
&=k_B\beta^2\int_0^h
\operatorname{sech}x\,
\sqrt{
h'^2\operatorname{sech}^2x+
\Delta^2\frac{\tanh x}{x}
}\,dh'.
 \label{eq:qubit_local_bound}
\end{align}
For any $\Delta >0$ this integral has a one-dimensional quadrature that cannot be obtained analytically. However, the commuting limit $\Delta=0$ allows an elementary analytical solution 
 \begin{align}
\Delta \mathcal B \big|_{\Delta=0}
&=k_B\beta^2\int_0^h
h'\operatorname{sech}^2(\beta h')\,dh'\nonumber\\
&=k_B\left[
\beta h\tanh(\beta h)-\ln\cosh(\beta h)
\right].
\end{align}
Comparing this result with the exact isothermal entropy change yields in the commuting limit $\Delta=0$, Eq. \eqref{comutingDS}, we obtain
\begin{equation}
\Delta \mathcal B
=|\Delta S_{\mathrm{iso}}|,
\qquad \text{at} \  \Delta=0.
\label{eq:qubit_bound_equality}
\end{equation}
This exact saturation of the integrated thermodynamic bound in the commuting limit, admits a direct physical interpretation, since the Hamiltonian becomes proportional to the generalized force, $\mathcal H=h(\partial \mathcal H/\partial h)$, implying that their equilibrium fluctuations are perfectly correlated. Consequently, the Kubo covariance reduces to the ordinary variance, and the Cauchy--Schwarz inequality underlying the thermodynamic bound is saturated. Physically, the field-induced entropy reduction is entirely determined by the redistribution of populations between the two Zeeman levels, without additional noncommuting contributions to the generalized-force fluctuations. As a result, the heat capacity and KMB metric contain precisely the fluctuation information required to determine the entropy response, yielding $|\Delta S_{\mathrm{iso}}|=\Delta\mathcal B$ for arbitrary longitudinal fields.

Figure~\ref{fig:qubit_integrated_bound} compares the absolute isothermal entropy change, $|\Delta S_{\mathrm{iso}}|$, with the integrated thermodynamic bound, $\Delta\mathcal B$, for different values of the longitudinal and transverse fields.  For finite transverse coupling, the noncommutativity between $\mathcal H$ and $\partial\mathcal H/\partial h$ introduces an off-diagonal contribution to the KMB metric, leading to a positive difference between the squared local bound and the squared entropy derivative. As shown in the figure, increasing $\Delta$ reduces the actual entropy change while increasing the integrated upper bound over the considered parameter range. The separation between the two quantities therefore becomes more pronounced, indicating that the bound becomes less tight as the transverse coupling increases. This behavior illustrates how the noncommuting contribution to the generalized-force fluctuations affects the tightness of the thermodynamic bound without producing a corresponding enhancement of the field-induced entropy reduction.
\begin{figure}[t]
    \centering
    \begin{minipage}[c]{\columnwidth}
        \centering
        \includegraphics[width=\columnwidth]{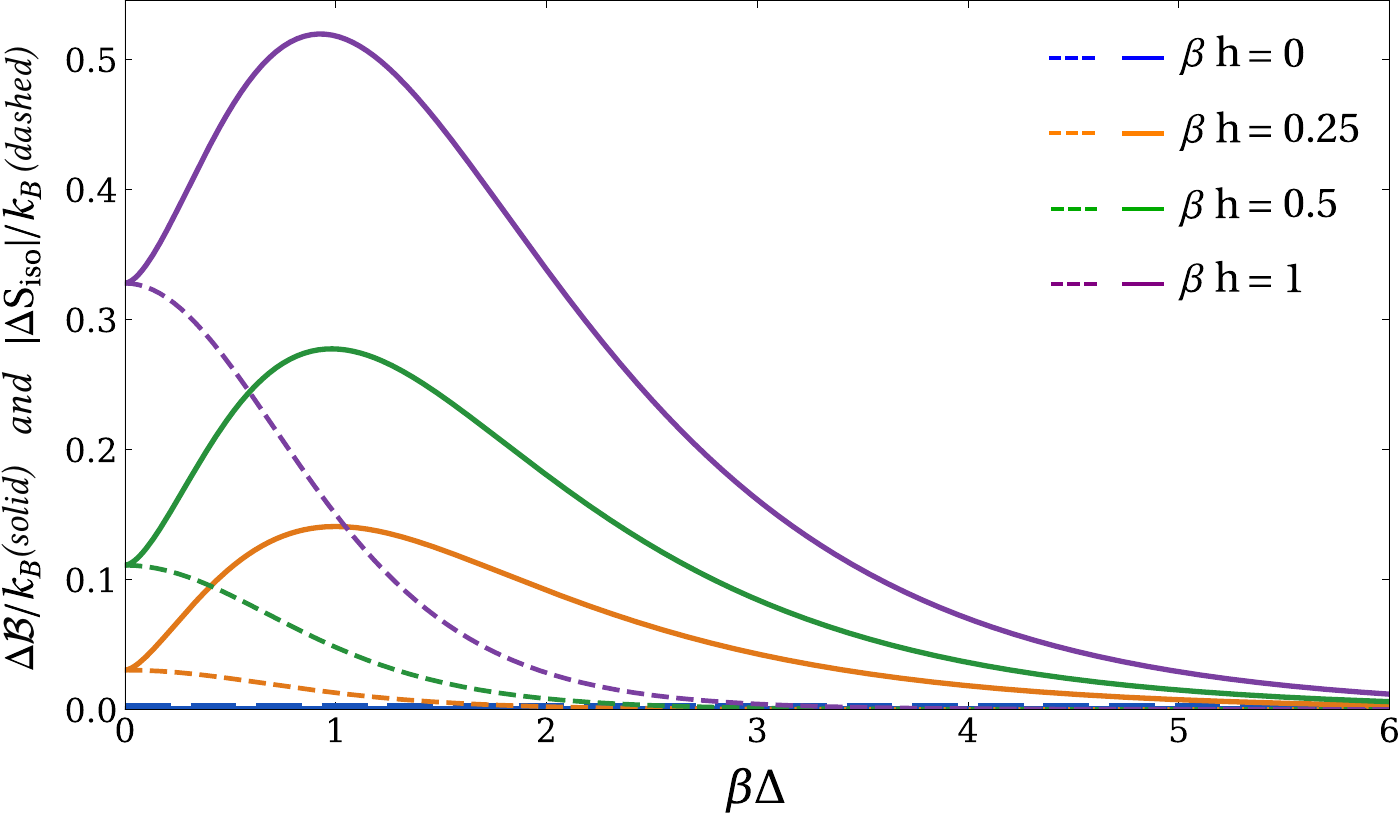}
        \par (a)
    \end{minipage}
    \\
    \begin{minipage}[c]{\columnwidth}
        \centering
        \includegraphics[width=\columnwidth]{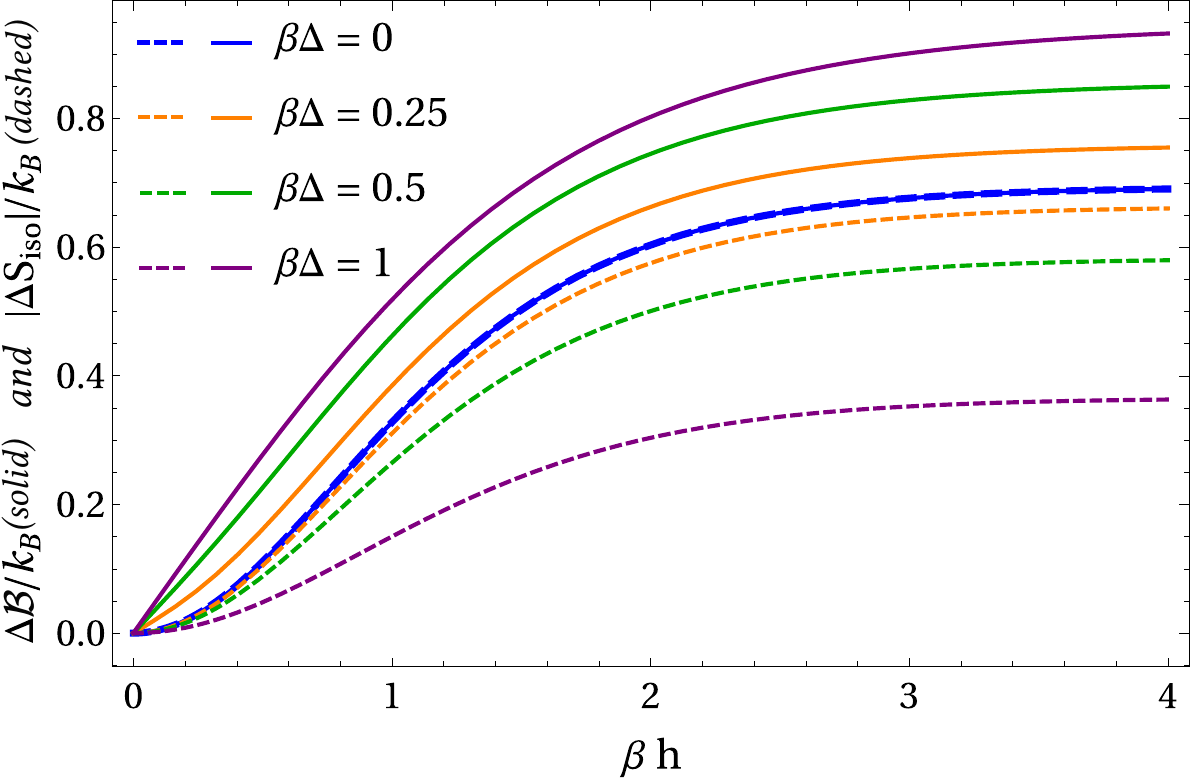}
        \par (b)
    \end{minipage}

    \caption{\justifying
    Comparison between the integrated thermodynamic
    bound, $\Delta\mathcal B(h,T)/k_B$ (solid lines),
    and the absolute isothermal entropy change,
    $|\Delta S_{\mathrm{iso}}(h,T)|/k_B$
    (dashed lines), for the two-level system
    with transverse and longitudinal fields.
    (a) Dependence on the dimensionless transverse
    coupling $\beta\Delta$ for fixed longitudinal
    fields $\beta h=0$, $0.25$, $0.5$, and $1$.
    For finite longitudinal fields, the integrated
    bound exhibits a nonmonotonic dependence on
    $\beta\Delta$, whereas the absolute entropy
    change decreases monotonically.
    (b) Dependence on the dimensionless longitudinal
    field $\beta h$ for $\beta\Delta=0$, $0.25$,
    $0.5$, and $1$.
    The bound is exactly saturated in the commuting
    limit, $\Delta=0$, where the Hamiltonian becomes
    proportional to the generalized force.
    For finite transverse coupling, the bound
    remains greater than the absolute entropy
    change for $h>0$, and both quantities approach
    finite values in the strong-field limit.}
    \label{fig:qubit_integrated_bound}
\end{figure}

As shown in Fig.~\ref{fig:qubit_integrated_bound}(a), n the limit $\Delta\gg h$, the transverse contribution dominates the Hamiltonian, and the energy gap becomes less sensitive to variations of the longitudinal field. When $\beta\Delta\gg1$, the equilibrium thermal excitations are exponentially suppressed, leading to a reduction of both the entropy change and its upper bound. However, these quantities approach zero at different rates: $|\Delta S_{\mathrm{iso}}|/k_B\sim2(\beta h)^2e^{-2\beta\Delta}$, whereas $\Delta\mathcal B/k_B\sim2\beta h\sqrt{\beta\Delta},e^{-\beta\Delta}$. Therefore, the actual entropy change decreases more rapidly than the integrated bound, even though their absolute difference eventually vanishes.

On the other hand, for a fixed, finite transverse field $\Delta>0$ in Figures~\ref{fig:qubit_integrated_bound}(b) , the integrated thermodynamic bound $\Delta\mathcal B$ should converge to a finite, transverse field-dependent plateau as $\beta h\gg1$. Unlike the commuting case, this plateau is not equal to $k_B\ln2$ or to the maximum isothermal entropy reduction. Thus, for the investigated values of $\beta\Delta$, the integrated bound approaches progressively higher plateaus, whereas the maximum entropy reduction decreases. This saturation of $\Delta\mathcal B$ at large fields reflects the suppression of equilibrium thermal excitations as the qubit becomes increasingly polarized. This convergence follows from the exponential suppression of the heat capacity as the qubit becomes increasingly polarized, while the off-diagonal contribution to the KMB metric decreases algebraically, as can be seen in Figure \ref{fig:kmb_qubit}.

{\color{red}
}

\section{Conclusions}

In this paper, we investigated the information-geometric bounds on the caloric response of quantum systems at thermal equilibrium. Starting from the quantum Maxwell relation, we established a connection between the isothermal entropy variation, the reversible adiabatic temperature response, and the canonical correlations described by Kubo covariance. Within this formulation, the mixed correlation between the Hamiltonian and the generalized force provides an exact representation of the equilibrium caloric response, whereas the canonical autocorrelation of the generalized force retains the contributions arising from noncommuting operators. By connecting this autocorrelation to the Kubo--Mori--Bogoliubov information metric, we expressed the isothermal entropy change in terms of an internal correlation contribution and a contribution weighted by the information metric. Furthermore, by introducing the relative quantum variance and employing the Cauchy--Schwarz inequality for the Kubo scalar product, we obtained an upper bound on the magnitude of the equilibrium caloric response involving the heat capacity and generalized-force fluctuations.

To examine the physical meaning of this bound, we considered an analytically solvable two-level system with transverse and longitudinal magnetic fields. Our results demonstrated that, in the commuting limit, the Hamiltonian becomes proportional to the generalized force, leading to the exact saturation of the integrated thermodynamic bound for arbitrary longitudinal fields. In this regime, the entropy reduction is entirely determined by the redistribution of thermal populations between the two energy levels. Conversely, for finite transverse coupling, the noncommutativity between the Hamiltonian and the generalized force produces a positive separation between the bound and the actual isothermal entropy change. Although the integrated bound approaches a finite value in the strong-field limit, this separation remains nonzero, indicating that the bound becomes less tight as the transverse coupling increases over the investigated parameter range. These results show that the information-geometric structure of equilibrium fluctuations provides a useful framework for characterizing the constraints on caloric responses in quantum systems. However, the present formulation is restricted to equilibrium thermodynamics and does not directly establish limits on the performance of complete thermal cycles. Its extension to finite-time processes, including the effects of driving protocols and system--environment interactions, will require a nonequilibrium description and constitutes a direction for future investigation.


\begin{acknowledgments}
The authors acknowledges the  support from Fundação de Amparo à Pesquisa do Estado da Bahia - FAPESB under grant number BOL2809/2025 and CNPq by grant number 446761/2025-7. 
\end{acknowledgments}

\section*{Author Declarations}

\subsection*{Conflict of interest}

The authors have no conflicts to disclose.

\subsection*{Data Availability}

The data that support the findings of this study are available from the corresponding author, upon reasonable request.

\bibliography{bib}

\appendix
\section{Theoretical Background}\label{ap:theo}

This section focuses on revisiting familiar concepts from thermodynamics and statistical mechanics, presenting them in a reformulated way and applying them in the quantum mechanical regime. We will employ the former, population-based framework, which is suitable for weak-coupling and quasi-static regimes, as commonly encountered in spin-cluster models and metal–complex working substances.\cite{cruz,cruz2022,cruz2022quantum}.

\subsection{Quantum Thermodynamics at Thermal Equilibrium}

Let us consider a quantum system represented in the energy eigenbasis \(\{ \lvert n \rangle \}\), which its Hamiltonian can be expressed as follows:
\begin{align}\label{eq:Hamiltonian}
\Hcal(\lambda) = \sum_n E_n(\lambda) |n\rangle \langle n|,
\end{align}
where $\lambda$ represents a tunable parameter that modifies the energy spectrum of the system, for example, an externally applied magnetic field \cite{bouton2021quantum,cruz2022,cruz_quantum_2025}. 

Neglecting possible non-equilibrium dynamics—in which time-dependent changes in the level populations would introduce additional contributions requiring a fully dynamical quantum thermodynamic framework, the system can be treated as being in thermal equilibrium at temperature $T$\(T\). In this regime, the density operator can be represented in the same energy eigenbasis as $\rho(\lambda,T) = \sum_n p_n(\lambda, T)\,|n\rangle\langle n|$, where
\begin{align}\label{eq:Population}
p_n(\lambda, T) = \frac{e^{-E_n(\lambda)/(k_B T)}}{\Zcal(\lambda, T)}
\end{align}
denotes the Boltzmann weight associated with each eigenstate $|n\rangle$, and $\Zcal(\lambda, T) = \mathrm{Tr}[e^{-E_n(\lambda)/(k_B T)}]$ is the corresponding partition function.

In this regard, the expectation value of an observable $\Acal$ is given by $\langle \Acal \rangle = \mathrm{Tr}(\rho \Acal)$. Thus, the internal energy $\langle E \rangle = U(\lambda, T)$ can be calculated through a thermal average of the Hamiltonian $\Hcal(\lambda)$:
\begin{align}
U(\lambda, T) = \langle \mathcal{H}(\lambda)\rangle = \operatorname{Tr}[\rho(\lambda, T) \mathcal{H}(\lambda)] = \sum_n p_n(\lambda, T) E_n(\lambda),
\end{align}
resulting in the quantum mechanical formulation of the first law of thermodynamics for a system at thermal equilibrium with temperature $T$ \cite{quan2009quantum,Quan:07}:
\begin{align}\label{eq:du}
dU &= \sum_n \left[p_n(\lambda, T) dE_n(\lambda) + E_n(\lambda) dp_n(\lambda, T)\right],\\
&= \dbar \Wcal + \dbar Q, 
\end{align}
where $\dbar \Wcal = \sum_n p_n(\lambda, T)\, dE_n(\lambda)$ and $\dbar Q = \sum_n E_n(\lambda)\, dp_n(\lambda, T)$ represent, respectively, the quantum work and quantum heat, as introduced by Alicki \cite{Alicki:18}. In this context, $\lambda$ can be interpreted as the external control (or workink) parameter of the system, since the performance of work on a quantum system can, in general, be described by a variation of this parameter in the Hamiltonian \cite{deffner2019quantum}.

The differential formulation of the first law of thermodynamics presented in Eq. \eqref{eq:du} provides an appropriate point of departure for understand the caloric aspects of a quantum system at thermal equilibrium, as it maintains consistency with the classical formalism of caloric effects \cite{DEOLIVEIRA201089}, because the Hamiltonian $H(\lambda)$ and the density operator $\rho(\lambda, T)$ commute, i.e., $[H(\lambda), \rho(\lambda, T)] = 0$, the subsequent mathematical analysis is simplified, as this commutation relation ensures that the quantum definitions of heat and work become equivalent to their classical counterparts \cite{deffner2019quantum,PhysRevE.102.062152}, while simultaneously allowing for the systematic incorporation of quantum mechanical features \cite{cruz_quantum_2025,cruz,cruz2022quantum,cruz2022}. Within this framework, a recent study has introduced a theoretical approach designed to unify the description of caloric effects and quantum thermodynamics under conditions of thermal equilibrium \cite{cruz_quantum_2025}, thereby establishing a rigorous formal correspondence between microscopic quantum properties and macroscopic caloric responses.

On the other hand, if we take into account a generalized form of the first law of thermodynamics \cite{quan2009quantum}:

\begin{equation}\label{eq:du_gen}
dU = -\sum_i Y_i dq_i + TdS,
\end{equation}
where 
\begin{equation}
Y_i = -\frac{\dbar \Wcal}{dq_i}
\label{eq:genforce}
\end{equation}
represents a generalized force applied on or by the system, and $q_i$ denotes an associated generalized coordinate \cite{quan2009quantum}, in which the subindex $i$ identifies the different forms of work that can be performed (mechanical, electric, or magnetic, among others) \cite{Franco2018Magnetocaloric}. Taking into account that the energy eigenbasis \(\{ \lvert n \rangle \}\) does not depend on the work parameter $\lambda$, we can use the Eq.s \eqref{eq:du} and  \eqref{eq:genforce} with $\lambda = q_i$, in order to find:
\begin{align}\label{eq:ehrenfest}
Y(\lambda, T) 
&=- \left\langle \frac{d \Hcal (\lambda)}{d \lambda}\right\rangle,
\end{align}
which can be interpreted as \textit{the Ehrenfest theorem} at thermal equilibrium \cite{cruz_quantum_2025}, where, in a quantum system, the generalized force associated with a control parameter $\lambda$ is defined as the thermal expectation value of the derivative of the Hamiltonian regarding that parameter \cite{cruz_quantum_2025}. This result has provided a conceptual and mathematical bridge between quantum and classical scenarios, since it allows classical perspectives about the caloric behavior of a thermodynamic system to be generalized to describe quantum systems at thermal equilibrium.

\subsection{Equilibrium Quantum Thermodynamic Maxwell Relation}
Conversely, the differential of Helmholtz free energy can be defined as \cite{reis2013fundamentals}:
\begin{align}
dF = \dbar \Wcal - SdT,
\end{align}
where  $S(\lambda,T)= -k_B\sum_n p_n(\lambda,T) \ln{\left[ p_n (\lambda,T)\right]}$ is the so-called Shannon entropy \cite{PhysRevE.102.062152}.

In this regard, considering definition of quantum work \cite{Alicki:18} and Eqs. \eqref{eq:du_gen} - \eqref{eq:ehrenfest} one can obtain:
\begin{align}\label{dF1}
dF(\lambda, T) = \left\langle \frac{d \Hcal (\lambda)}{d \lambda}\right\rangle d\lambda - S(\lambda, T) dT.
\end{align}

Since \( F = F(\lambda, T) \), we can alternatively express:
\begin{align}\label{dF2}
dF(\lambda, T) = \left(\frac{\partial F}{\partial \lambda}\right)_T d\lambda + \left(\frac{\partial F}{\partial T}\right)_\lambda dT.
\end{align}

If we compare both Eq.s \ref{dF1} and \ref{dF2}, we can obtain the thermodynamic relations: \cite{cruz_quantum_2025}:
\begin{align}\label{eq:dF3}
S = -\left(\frac{\partial F}{\partial T}\right)_\lambda \quad \text{and} \quad \left\langle \frac{d \Hcal (\lambda)}{d \lambda}\right\rangle = \left(\frac{\partial F}{\partial \lambda}\right)_T.
\end{align}

From the equations above, we can derive the quantum counterparts of the Maxwell relations for the Helmholtz free energy for a quantum system at thermal equilibrium \cite{cruz_quantum_2025}:
\begin{equation}\label{eq:mx}
\left(\frac{\partial S}{\partial \lambda}\right)_T= - \left(\frac{\partial }{\partial T}\left\langle \frac{d \Hcal (\lambda)}{d \lambda}\right\rangle\right)_\lambda
\end{equation}

\section{Temperature Derivatives and Covariance in Quantum Statistical Mechanics}
\label{ap:01}

Let us consider a quantum system in thermal equilibrium and a generic observable $\Acal$, in which
\begin{align}
\langle \Acal \rangle &= \mathrm{Tr}[\rho \Acal], 
\qquad 
\rho = \frac{e^{-\beta \Hcal}}{\Zcal}, 
\qquad 
\beta = \frac{1}{k_B T},
\end{align}
with $\Zcal=\mathrm{Tr}[e^{-\beta \Hcal}]$, being the partition function. The temperature derivative can be written as

\begin{equation}
\frac{\partial}{\partial T}
=
\frac{\partial \beta}{\partial T}
\frac{\partial}{\partial \beta}
=
- \frac{1}{k_B T^2} \frac{\partial}{\partial \beta}.
\end{equation}

\begin{align}
\frac{\partial \langle \Acal \rangle}{\partial T}
&=
- \frac{1}{k_B T^2}
\frac{\partial}{\partial \beta}
\left[
\frac{\mathrm{Tr}(e^{-\beta \Hcal} \Acal)}{\Zcal}
\right].
\end{align}

The expectation value for an observable of a quantum system in thermal equilibrium is given by
\begin{equation}
\langle \Acal \rangle =
\frac{\mathrm{Tr}(e^{-\beta \Hcal} \Acal)}{\Zcal},
\end{equation}

Since both $\Acal$ and $\Hcal$ do not depend explicitly on $\beta$, and applying the quotient rule, one obtains
\begin{align}\label{eq:thermal_deriv}
\frac{\partial \langle \mathcal{A} \rangle}{\partial T} &= -\frac{1}{k_B T^2} \frac{\partial}{\partial \beta} \left( \frac{\text{Tr}(e^{-\beta \mathcal{H}} \mathcal{A})}{\text{Tr}(e^{-\beta \mathcal{H}})} \right) \nonumber \\
&= -\frac{1}{k_B T^2} \frac{1}{\Zcal} \text{Tr}\left( \frac{\partial e^{-\beta \mathcal{H}}}{\partial \beta} \mathcal{A} \right) + \frac{1}{k_B T^2} \frac{\text{Tr}(e^{-\beta \mathcal{H}} \mathcal{A})}{\Zcal^2} \frac{\partial \Zcal}{\partial \beta} \nonumber \\
&=
-\frac{1}{k_B T^2}\frac{1}{\Zcal^2}
\left[
\left( \frac{\partial \left[\mathrm{Tr}(e^{-\beta \Hcal} \Acal)\right]}{\partial \beta} \right) \Zcal
-
\mathrm{Tr}(e^{-\beta \Hcal} \Acal) \left( \frac{\partial \Zcal}{\partial \beta} \right)
\right].
\end{align}
The second term of the above equation can be rewritten as:
\begin{align}
    \frac{\partial \Zcal}{\partial \beta} =\frac{\partial}{\partial \beta} \text{Tr}[e^{-\beta \mathcal{H}}] = \text{Tr}\left[ \frac{\partial e^{-\beta \mathcal{H}}}{\partial \beta}  \right]
\end{align}
{
   Considering \(\mathcal{H} = \mathcal{H}_{\mathrm{int}} + \mathcal{H}_{\mathrm{ext}}\) where $[\mathcal{H}_{\mathrm{int}}, \mathcal{H}_{\mathrm{ext}}] \neq 0$, the constituent operators entering the Hamiltonian do not commute with each other (for example, in the Ising model with a transverse field), then the derivative with respect to the inverse temperature is given by
\begin{align}\label{derivative_exp}
\frac{\partial}{\partial\beta} e^{-\beta\mathcal{H}} =-\mathcal{H}e^{-\beta\mathcal{H}},
\end{align}
since, despite the noncomutativity between the Hamiltonian terms, the total Hamiltonian still commutates with its exponential $[\mathcal{H},e^{-\beta\mathcal{H}}]=0$.

In a more general way, the derivative of an operator exponential can be expressed through the Duhamel principle \cite{evans2010pde,pazy1983semigroups}, which preserves the operator ordering when the exponential and its derivative do not commute. In this scenario, we can introduce a parameter $\alpha$ as an auxiliary integration variable, which allows a continuous average of all possible orderings of the product between the Hamiltonian and its exponential (Feynman parameterization). In the present case, this identity takes the form
\begin{align}\label{eq:duhamel}
\frac{d}{d\beta}e^{-\beta\mathcal{H}} &=-\int_0^1 d\alpha\,
e^{-\alpha\beta\mathcal{H}} \mathcal{H}
e^{-(1-\alpha)\beta\mathcal{H}}
\end{align}
which preserves the the commutation relation between the Hamiltonian and its exponential in Eq. \eqref{derivative_exp}.
}

Applying this condition to the derivative of the exponential in Eq. \eqref{eq:duhamel} into the first term of Eq. \eqref{eq:thermal_deriv}:
\begin{align}
\text{Tr}\left( \frac{\partial e^{-\beta \mathcal{H}}}{\partial \beta} \mathcal{A} \right) = - \text{Tr} \left( \int_{0}^{1} e^{-\alpha \beta \mathcal{H}} \mathcal{H} e^{-(1-\alpha) \beta \mathcal{H}} d\alpha \cdot \mathcal{A} \right)
\end{align}
Since the trace and the integral are linear operators, we can swap their orders:
\begin{align}\label{eq:thermal_deriv2}
\text{Tr}\left( \frac{\partial e^{-\beta \mathcal{H}}}{\partial \beta} \mathcal{A} \right)= - \int_{0}^{1} \text{Tr} \left( e^{-\alpha \beta \mathcal{H}} \mathcal{H} e^{-(1-\alpha) \beta \mathcal{H}} \mathcal{A} \right) d\alpha
\end{align}
{Since the Hamiltonian commutes with its exponential, the integrand in Eq. \eqref{eq:thermal_deriv2} is independent of the auxiliary parameter $\alpha$. Therefore, the integral reduces to the ordinary thermal average of the operator product $\mathcal{H}\mathcal{A}$, even when
$[\mathcal{H},\mathcal{A}]\neq 0$.}
Considering the general case in which $[\Hcal,\Acal]\neq 0$, substituting on Eq. \eqref{eq:thermal_deriv2} Eq. \eqref{eq:thermal_deriv} and applying the cyclic property of the trace in the last term of Eq. \eqref{eq:thermal_deriv} we obtain
\begin{align}\label{eq:thermal_deriv_final}
\frac{\partial \langle \mathcal{A} \rangle}{\partial T} &= -\frac{1}{k_B T^2} \frac{\partial}{\partial \beta} \langle \mathcal{A} \rangle \nonumber \\
&= \frac{1}{k_B T^2} \left[ \int_0^1 \frac{\text{Tr} [e^{-\alpha \beta \mathcal{H}} \mathcal{H} e^{-(1-\alpha) \beta \mathcal{H}} \mathcal{A} ]}{\Zcal} d\alpha - \langle \mathcal{H} \rangle \langle \mathcal{A} \rangle \right].
\end{align}

Here, we  can introduce the \textit{Canonical Kubo Correlation}:
\begin{align}\label{eq:kubo}
\langle \mathcal{H} , \mathcal{A} \rangle_{\text{Kubo}} = \int_{0}^{1} \langle e^{\alpha \beta \mathcal{H}} \mathcal{H} e^{-\alpha \beta \mathcal{H}} \mathcal{A} \rangle d\alpha - \langle \mathcal{H} \rangle \langle \mathcal{A} \rangle
\end{align}

{
However, since $e^{\alpha\beta\mathcal H}\mathcal H e^{-\alpha\beta\mathcal H}=\mathcal H$,
\begin{align}\label{eqcov}
\langle\mathcal H,\mathcal A\rangle_{\mathrm{Kubo}}
&=
\langle\mathcal H\mathcal A\rangle
-\langle\mathcal H\rangle\langle\mathcal A\rangle\nonumber\\
&=\operatorname{Cov}(\mathcal{H},\mathcal{A}).
\end{align}

Therefore, although the constituent terms of the Hamiltonian and the observable
$\mathcal{A}$ do not necessarily commute, the canonical correlation involving the total Hamiltonian reduces to the ordinary equilibrium covariance. This result is a consequence of the commutation relation $[\rho,\mathcal{H}]=0$ and remains consistent with the symmetry of the Kubo-Mori-Bogoliubov scalar product.
}

Using one more time the cyclic property of the trace, and the symmetry of the  \textit{Kubo-Mori-Bogoliubov (KMB) scalar product} \cite{Lutz_2019,floerchinger2026responsetheoryquantumfields,Miller_2025},  $\langle \mathcal{H} , \mathcal{A} \rangle_{\text{Kubo}} = \langle \mathcal{A} , \mathcal{H} \rangle_{\text{Kubo}}$, we can identify Eq. \eqref{eq:kubo} in \eqref{eq:thermal_deriv_final} as:
\begin{align}
\frac{\partial \langle \mathcal{A} \rangle}{\partial T} = \frac{1}{k_B T^2} \langle \mathcal{H} , \mathcal{A} \rangle_{\text{Kubo}}.
\end{align}

{
It is important to emphasize that the reduction of the Kubo correlation between the total Hamiltonian and the observable $\mathcal{A}$ to the ordinary equilibrium covariance in Eq. \eqref{eqcov} does not invalidate the Kubo representation expressed in Eq.~\eqref{eq:thermal_deriv_final}. In fact, this equivalence is an exact property of the canonical equilibrium condition $[\rho,\mathcal{H}]=0$ \cite{kubo1957,petz1994geometry,PETZ199681}. Therefore, the temperature derivative of $\langle\mathcal{A}\rangle$ can be expressed exactly in terms of the Kubo-Mori-Bogoliubov canonical correlation, even when $[\mathcal{H},\mathcal{A}]\neq0$ \cite{kubo1957,Shitara_2016}.

However, this equivalence does not extend, in general, to the canonical autocorrelation of the generalized-force operator $\mathcal{A}$. In this case, the integral retains the effects of noncommutativity, leading to
\begin{align}
\langle\mathcal{A},\mathcal{A}
\rangle_{\mathrm{Kubo}}
&=
\int_0^1 d\alpha\,
\left\langle
e^{\alpha\beta\mathcal{H}}
\mathcal{A}
e^{-\alpha\beta\mathcal{H}}
\mathcal{A}
\right\rangle
-\langle\mathcal{A}\rangle^2,
\end{align}
which generally differs from the ordinary variance when $[\mathcal{H},\mathcal{A}]\neq0$. In particular, the canonical autocorrelation satisfies
\begin{align}
0\leq
\langle\mathcal{A},\mathcal{A}
\rangle_{\mathrm{Kubo}}
\leq
\operatorname{Var}(\mathcal{A}),
\end{align}
where the difference between these quantities characterizes the noncommuting contribution to the equilibrium fluctuations of the observable, defined in the \textit{Quantum Variance} introduced by Frerot and Roscilde \cite{Frerot_2016}, which characterizes the noncommuting contribution to equilibrium fluctuations:
\begin{align}
\operatorname{Var}_{Q}(\mathcal{A})
&=
\operatorname{Var}(\mathcal{A})
-
\langle\mathcal{A},\mathcal{A}
\rangle_{\mathrm{Kubo}}
\geq 0.
\end{align}

This distinction becomes particularly relevant in the linear response to an external control parameter. For a Hamiltonian of the form $\mathcal{H}(\lambda)=\mathcal{H}_0+ \lambda\mathcal{A}$, with $\mathcal{A}$
independent of $\lambda$, the isothermal
static susceptibility can be expressed as
\begin{align}
\chi_{\mathcal{A}}
&=
-\left(
\frac{\partial\langle\mathcal{A}\rangle}
{\partial\lambda}
\right)_T
\nonumber\\
&=
\beta\langle\mathcal{A},\mathcal{A}
\rangle_{\mathrm{Kubo}}.
\end{align}
Consequently, the Kubo-Mori-Bogoliubov information metric associated with the
family of Gibbs states is given by
\begin{align}
\mathcal I_{\mathrm{KMB}}
&=
\beta^2
\langle\mathcal{A},\mathcal{A}
\rangle_{\mathrm{Kubo}}
\nonumber\\
&=
\beta\chi_{\mathcal{A}},
\end{align}
establishing a direct connection between the canonical correlation, the static
susceptibility, and quantum information geometry \cite{Shitara_2016,NAKAMURA2025130286}.

Thus, the Maxwell relation expressed in terms of Kubo covariance remains exact, while the role of noncommutativity becomes more explicit in the canonical autocorrelation of the generalized-force operator. In this way, the Kubo formalism provides a consistent connection between equilibrium caloric responses, static susceptibilities, and quantum information geometry, which will be explored in the main text.
}

\end{document}